\documentclass[11pt,a4paper]{article}
\usepackage[margin=26mm,top=24mm,bottom=24mm]{geometry}
\usepackage[T1]{fontenc}
\usepackage{lmodern,amsmath,amssymb,amsthm,mathtools,microtype}
\usepackage{booktabs,enumitem,xcolor,tikz}
\usetikzlibrary{arrows.meta,calc,positioning,decorations.pathreplacing,fit}
\definecolor{blueink}{HTML}{143C63}
\definecolor{pine}{HTML}{006862}
\definecolor{rust}{HTML}{AD410D}
\definecolor{grayink}{HTML}{475764}
\usepackage[font=small,labelfont=bf]{caption}
\usepackage[colorlinks,linkcolor=blueink,urlcolor=blueink,citecolor=pine,bookmarksnumbered,pdfencoding=auto]{hyperref}
\newtheorem{theorem}{Theorem}
\newtheorem{lemma}[theorem]{Lemma}
\newtheorem{corollary}[theorem]{Corollary}
\newtheorem{proposition}[theorem]{Proposition}
\newcommand{\OPT}{\mathrm{OPT}}

\newcommand{\A}{\mathcal A}
\newcommand{\dem}{\mathcal P}
\newcommand{\E}{\mathbb E}

\newcommand{\dd}{\,\mathrm{d}}
\newcommand{\out}{\delta^+}
\newcommand{\inn}{\delta^-}
\newcommand{\BCR}{\textup{Forest-BCR}}

\setlist{leftmargin=1.6em,topsep=4pt,itemsep=2.3pt,parsep=0pt}
\tikzset{>={Stealth[length=2mm]},every picture/.style={font=\small},
dot/.style={circle,fill=blueink,inner sep=1.7pt},
vertex/.style={circle,draw=blueink,fill=white,inner sep=1pt,minimum size=5.8mm},
link/.style={draw=blueink,line width=.9pt},
road/.style={draw=pine,line width=1.1pt},
extra/.style={draw=rust,line width=1.05pt},
fade/.style={draw=grayink!65,line width=.65pt},
part/.style={draw=pine,dashed,fill=pine!6,rounded corners=5pt},
tag/.style={text=blueink,font=\sffamily\small}}

\newcommand{\op}{\mathrm{ALG}}
\newcommand{\loc}{C_{\mathrm{loc}}}
\newcommand{\pair}{C_{\mathrm{pair}}}
\newcommand{\ex}{\mathcal D}
\title{\vspace{-2.1em}\bfseries Rounding the Bidirected Cut Relaxation\\[2pt]
for Steiner Forest Below Two}
\author{Morteza Alimi$^{1}$ \qquad Jaros{\l}aw Byrka$^{2}$ \qquad
Krzysztof {\L}ukasiewicz\\[5pt]
\small $^{1}$University of Augsburg, Germany \qquad
$^{2}$University of Wroc{\l}aw, Poland}
\date{}
\hypersetup{pdftitle={Rounding the Bidirected Cut Relaxation for Steiner Forest Below Two},pdfauthor={Morteza Alimi, Jaros{\l}aw Byrka, Krzysztof {\L}ukasiewicz}}
\begin{document}
\maketitle

\begin{abstract}
We give a deterministic polynomial-time rounding algorithm for
Forest-BCR, the bidirected cut relaxation for Steiner Forest in which
each demand chooses a fractional assignment to roots. Given
a graph with nonnegative rational edge costs, a list of vertex pairs
and a rational feasible point of cost $B$, it connects every pair
for at most $(2-1/115000)B$. The integrality gap bound also holds
for real costs.

We compare two ways to complete a forest. The first contracts selected
connections and reruns moat growth. If the best of these trials costs
$2B-s$, the second returns a forest of cost at most $B+114846s$.
The key is a concentration bound for the fractional assignments of
pairs to roots. During growth, credit each root twice its largest
share among pairs still separated, one copy for each endpoint
component. Summed over roots and integrated over time, this credit
is at least $B-15953s$. We prove the bound by shortening paths that
reuse capacity while preserving enough crossings to join them in
the graph. The second algorithm buys paths for isolated pairs of
components. A pruning lemma bounds the capacity needed for the
remaining demands.
\end{abstract}

\section{Introduction}

In Steiner Forest we are given an undirected graph with nonnegative
edge costs and a list of vertex pairs, called \emph{demands}. We seek
a minimum-cost forest connecting the two endpoints of every demand.
Deciding which demands should share a tree is part of the problem.

The classical algorithms of Agrawal, Klein and Ravi~\cite{AKR95} and
Goemans and Williamson~\cite{GW95} achieve a factor of two. The
primal-dual analysis of Goemans and Williamson bounds the cost by twice
the value of the \emph{undirected cut relaxation}, which requires one
unit of capacity across every cut separating a demand. This comparison
is tight in the limit. Ahmadi, Gholami, Hajiaghayi, Jabbarzade and
Mahdavi~\cite[Theorem~1]{AGHJM25} broke the factor of two for Steiner
Forest with a $(2-10^{-11})$-approximation. Gupta and
Traub~\cite[Theorem~1.1]{GT26} improved the factor to $1.994$. Both
guarantees compare the output to an optimum \emph{forest}. Can we
beat two against the value of a polynomial-time solvable relaxation?

The bidirected cut relaxation studied by Byrka, Grandoni and
Traub~\cite{BGT26}, denoted by \BCR, lets demands choose their trees
fractionally. Each demand distributes one unit among vertices called
\emph{roots}. For each root we buy a separate set of directed arc
capacities, which we call a \emph{row}. If a demand assigns a share
$p$ to a root, each endpoint must be able to send $p$ units to the
root in its row. These tests are separate. Many endpoints may use
the same arc, each up to its full capacity. Byrka, Grandoni and
Traub~\cite[Theorem~1.4 and ensuing discussion]{BGT26}
proved a lower bound of $3/2$ on the integrality gap of \BCR\ and
asked whether it is strictly less than two.

\begin{theorem}\label{thm:main}
For every list of demand pairs and every feasible \BCR\ point of cost
$B$, there is a forest of cost at most $(2-1/115000)B$ meeting all
demands. For rational costs and a rational point one can find such
a forest deterministically in polynomial time.
\end{theorem}

Hence the integrality gap, the supremum of the ratio of the minimum
forest cost to the positive LP optimum, is at most $2-1/115000$.
We impose no lower bound on the positive shares.

\paragraph{Formal verification.}
We have formalized Theorem~\ref{thm:main} in Lean~4, including the proof
that the deterministic rounding algorithm runs in polynomial time for
rational inputs. The source files and instructions for checking the
proof are available on Zenodo~\cite{ABL26}.

\paragraph{Concurrent work.}
While preparing this manuscript we learned that Lu and
An~\cite[Theorem~1.1]{LA26} had independently proved an upper bound
of $2-10^{-80}$ on the same integrality gap. Both proofs track the
largest share at each root among demands still separated during
moat growth. Lu and An~\cite[Theorem~2.3]{LA26} use ordinary
growth and show that the integral of these maxima is large when the
optimum forest costs nearly twice the fractional cost. We use an
LP-dependent growth rule and bound the shortfall in this integral
by the savings achieved in explicit rounding trials. Lu and
An~\cite[Section~9]{LA26} also ask whether a factor strictly below two
relative to \BCR\ can be achieved in polynomial time. Our algorithm
tests explicitly constructed networks and works with intervals of flow,
for which we obtain a polynomial bound on the number of splits.

\subsection{What the root assignments capture}

Write $U^*$ and $B^*$ for the optima of the undirected cut relaxation
and \BCR, respectively, and $\OPT$ for the minimum forest cost. Then
\[
                        U^*\le B^*\le\OPT .
\]
Indeed, summing both orientations over all rows gives feasible
undirected capacities. For each demand cut and each root, the endpoint
on the shore opposite the root must be able to send its share across
the cut. To encode a forest in \BCR, direct each tree toward one of
its vertices and assign all its demands to that root.

\paragraph{A cut bound and a root bound.}
Consider the unit-cost complete graph on $n\ge3$ vertices with demands
$\{s,v\}$ for all $v\ne s$. Half a unit on each edge of a Hamiltonian
cycle suffices for the undirected LP, and summing the singleton cuts
gives the matching lower bound $U^*=n/2$. Even the lifted-cut
relaxation of K\"onemann, Leonardi, Sch\"afer and van
Zwam~\cite[Lemma~5.7 in the author version]{KLSZ08} has value $n/2$ on this instance.

For \BCR\ we can count a full unit for each demand. Fix a row $r$.
Charge the share of $\{s,v\}$ in this row to capacity leaving $v$ if
$v\ne r$, and to capacity leaving $s$ if $v=r$. Each charge is
justified by a singleton cut, and the charged vertices are distinct
within the row. Summing over rows gives $B^*\ge n-1$, so $B^*=\OPT$.
Without a common endpoint, several demands may have to charge
the same outgoing capacity.

\paragraph{Related formulations.}
Magnanti and Raghavan~\cite[Section~5.1]{MR05}
already allow several terminal sets to share a root. Formulation~(6)
of Schmidt, Zey and Margot~\cite[Section~3]{SZM21} assigns terminal
sets to representatives and separates capacities by representative.
Take the sets to be the nontrivial components of the demand graph.
Reverse the arcs in each representative's row and give every pair
in a set the assignment of that set. The shares sum to one by~(6b).
For a shore containing an endpoint but missing the representative,
applying~(6a) to the opposite shore gives the required outgoing
capacity. By~(6c) and~(6e), the total capacity on each edge, summed
over representatives and both directions, is at most the amount
paid for on that edge. Thus every feasible point of their LP
relaxation yields a \BCR\ point of no larger cost.

In \BCR\ each pair can choose its own assignment and any vertex
may serve as a root. Replacing the list of demands by another list inducing the
same connected components on the terminals preserves every feasible
forest but can change $B^*$~\cite[Theorem~1.2]{BGT26}.

\paragraph{Two special cases.}
If the graph formed by the demand pairs on their endpoints is
connected, any feasible forest connects all terminals. For the usual
Steiner Tree bidirected cut relaxation, the choice of terminal root
does not affect the projection onto undirected edge
variables~\cite[Theorem~9]{GM93}. Byrka, Grandoni and
Traub~\cite[Theorem~1.3]{BGT26} showed that even allowing the separate
fractional root choices of \BCR\ gives the same optimum as the tree
relaxation in this case. Thus the Steiner Tree gap bounds of $1.9988$
by Byrka, Grandoni and Traub~\cite{BGT24} and $1.898$ by Paschmanns
and Traub~\cite[Theorem~1.1]{PT26} apply.

With several demand components, even the union of optimum trees for
the individual components can be arbitrarily expensive. Take $k$
disjoint pairs $\{u_i,v_i\}$ with an edge of cost one for each pair.
Add two vertices $a,b$ joined by a unit-cost edge, and edges $u_i a$
and $v_i b$ of cost $1/k^2$ for every $i$. Each pair has its own
edge as its unique shortest path. Their union costs $k$, yet the
tree through $a$ and $b$ costs only $1+2/k$.

A different restriction is to require all capacities and shares
to be multiples of $1/2$. For such points Byrka, Grandoni and
Traub~\cite[Theorem~1.1]{BGT26} gave a $16/9$ rounding by repeated
contraction. Alimi~\cite[Theorem~1.1]{Ali26} improved the analysis
to $8/5$. For unrestricted points even a single demand may spread its
unit among arbitrarily many roots. Our argument uses the evolution
of the largest remaining shares during moat growth.

\subsection{Overview of the rounding argument}

We take the cheaper of two forests. The first is the best of six
trials that complete a forest by timed moat growth. One trial
starts with no purchases. The other five first select connections
to buy. The second forest is obtained by buying shortest paths for
certain pairs of parts and then running ordinary moat growth. We relate their costs $\loc$
and $\pair$ through the saving $s$ of the first forest. We prove
\[
         \loc=2B-s,\qquad s\ge0,\qquad
         \pair\le B+114846s .
\]
Thus if the first forest barely improves on $2B$, the second costs
close to $B$. The difficulty is to deduce useful structure from
the failure of just the connections we test.

\paragraph{Which connections are worth buying?}
Start with singleton parts. Each part separating a demand grows at
unit rate, paying toward every edge leaving it. Merge parts whenever
an edge between them becomes tight. Ahmadi et al.~\cite{AGHJM25}
and Gupta and Traub~\cite[Section~2]{GT26} allow growth to continue
beyond demand separation using a budget. We use the LP to decide
when to continue. We grow a nonseparating part if the total LP
capacity (the \emph{load}) across its cut exceeds
$7/5$. This choice ensures that every inactive part has load at most
$7/5$, a property we will need when removing capacity. Every growing
part has load at least one, so total growth is at most $B$.

Pruning gives a forest costing at most twice the total growth.
Suppose we buy a connection between three vertices whose parts
are distinct and growing for one time unit. Contracting the
connection saves at least two units of growth over that interval,
worth four against its cost. We credit a collection of purchases
only for the mergers they jointly induce among growing parts.
This is the timed contraction idea of Gupta and Traub~\cite[Section~3]{GT26}.

\paragraph{How much do two parts account for?}
At time $t$ let $p_*^r(t)$ be the largest share assigned to root $r$
by a demand whose endpoints still lie in different parts, or zero
if there is no such demand. Both parts of a maximizing demand have
load at least $p_*^r(t)$ in row $r$, even when one contains $r$.
Thus
\[
        M:=2\int_0^\infty\sum_r p_*^r(t)\dd t\le B .
\]
We prove $B-M\le15953s$. Thus if the timed trials save little,
two parts per row account for almost the entire LP cost after
integration. Why is it hard to bound the rest?

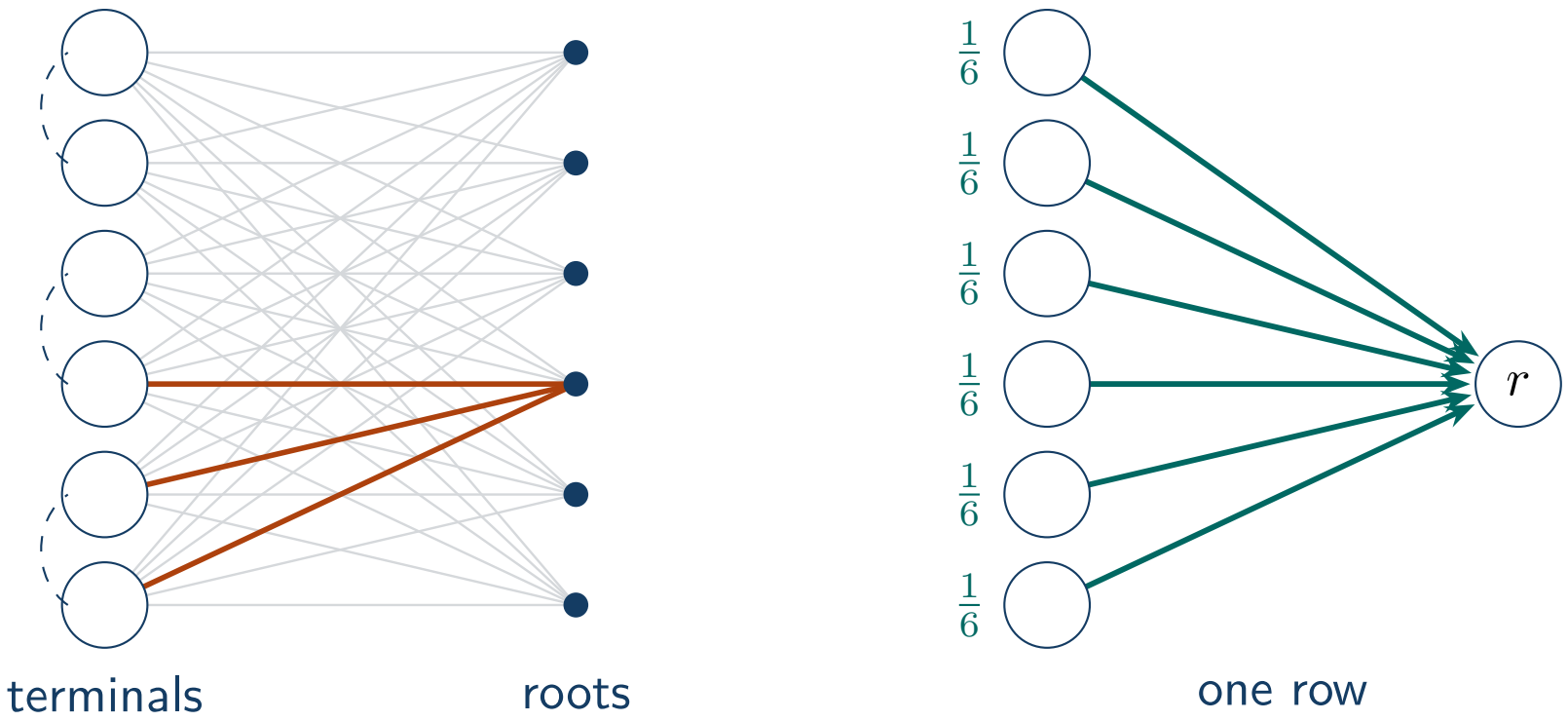
\begin{figure}[htb]\centering
\begin{tikzpicture}[x=1cm,y=.75cm]
\foreach \i in {0,...,5}{
 \foreach \j in {0,...,5}{
  \draw[grayink!23,line width=.45pt] (0,\i)--(3.2,\j);
 }
}
\foreach \i in {0,1,2}{\draw[extra] (0,\i)--(3.2,2);}
\foreach \i in {0,...,5}{
 \node[vertex] at (0,\i) {};
 \node[dot] at (3.2,\i) {};
}
\foreach \i/\j in {0/1,2/3,4/5}{
 \draw[blueink,dashed] (-.25,\i) to[bend left=56] (-.25,\j);
}
\node[tag] at (0,-.8) {terminals};
\node[tag] at (3.2,-.8) {roots};
\begin{scope}[shift={(6.4,0)}]
\foreach \i in {0,...,5}{
 \draw[road,->,shorten >=3.25mm] (0,\i)--(3.2,2);
 \node[vertex] at (0,\i) {};
 \node[left,text=pine] at (-.28,\i) {$\tfrac16$};
}
\node[vertex] at (3.2,2) {$r$};
\node[tag] at (1.6,-.8) {one row};
\end{scope}
\end{tikzpicture}
\caption{Six terminals, paired as indicated by the dashed lines.
All edges have cost one. In the row on the right, two terminals account
for $2/6$ of the load. The other four contribute $4/6$.
The three highlighted edges on the left connect three growing parts.}
\label{fig:star}
\end{figure}

Take the complete bipartite graph with $2m$ vertices on each side,
$m\ge2$, and unit edge costs. Pair the left vertices as in
Figure~\ref{fig:star}. Each demand assigns $1/(2m)$ to each right
vertex. In the row of such a root, buy capacity $1/(2m)$ on each arc
from a left vertex to the root. Only the left vertices grow, all for
one time unit. We have $B=2m$ and $M=2$. Counting a third terminal in
every row would account for just one further unit. Yet joining any
three left vertices through a right vertex costs three and earns
credit four. Joining all $2m$ at once costs $2m$ and earns credit
$2(2m-1)$. We need to find profitable groups even when the paths to
a root have different lengths and share capacity.

\paragraph{From a maximum to a sum.}
To turn the example into an argument, we face two obstacles. First,
the flows that certify the individual shares need not coexist. If
we count every path separately, many paths may pay for the same
detour. If we insist on simultaneous flows, we may lose most of the
mass we hoped to count. Second, even if two paths must cross the
same cuts of the growth history, they may be disjoint in the graph.
Both issues also arise in Lu and An~\cite[Sections~4--6]{LA26}.

We order demands by decreasing time to connection. The successive
increases of the running maximum in each row can be routed
simultaneously for one chosen endpoint per demand. This gives us
paths to which other terminals can attach. We then handle the
remaining shares individually. We try to stop each path soon after
its part stops earning credit, attaching it to a longer-lived path
at the same point of the same edge. To control repeated charges for
detours, we take shortcuts near earlier terminals. A shortcut may
destroy precisely the meeting point that another path needs. We
therefore keep track of the crossings that survive, and test the
connections offered by paths that compete for a crossing. This
allows us to charge the \emph{sum} of the remaining contributions
to savings in the timed trials.

\paragraph{Rounding when two parts suffice.}
Small $B-M$ alone does not force the remaining demands to form
isolated pairs of parts. For example, take two unit-cost edges $ab,ac$,
each also a demand, and send one unit from $a$ to $b$ in row $b$ and
one from $a$ to $c$ in row $c$. All three singletons grow until time
$1/2$. Here $M=B=2$, yet neither demand is ever isolated during growth.
The common part $\{a\}$ has load two.

The timed trial without
purchases gives a second estimate. Since it costs at most twice
the total growth, the integral of the loads in excess of one over
all separating parts is at most $s/2$.

Suppose two separated demands $i,j$ cross the same part $U$.
Writing $p_i^r$ for the share of $i$ at $r$, the load of $U$ is at
least
\[
  \sum_r\max\{p_i^r,p_j^r\}
       =1+\tfrac12\sum_r|p_i^r-p_j^r| .
\]
Thus a nearly tight cut forces nearly identical root assignments.
If $i$ and $j$ lead to different parts, three parts have load at
least $\min\{p_i^r,p_j^r\}$ in row $r$. Even after crediting two
parts in $M$, the load left over, summed over rows, is at least
\[
   \sum_r\min\{p_i^r,p_j^r\}=1-\tfrac12\sum_r|p_i^r-p_j^r| .
\]
Together the two estimates charge at least one unit per unit of
time whenever such a conflict occurs. This explains why we seek
isolated pairs. To bound the \emph{cost} of completing the forest
we must also account for how many demands are involved at once.

An isolated pair consists of two parts with identical nonempty
lists of crossing demands. This is the notion of an autarkic pair
from Ahmadi et al.~\cite{AGHJM25} in the form used by Gupta and
Traub~\cite{GT26}. We select occurrences using the
loads of the parts and the vectors of root shares. Two selected
occurrences with even one crossing demand in common must have exactly
the same list. We buy a shortest path for one representative demand
per distinct list.

Connecting the representative need not connect the other demands on
its list, since the parts record the history of growth and need not
be connected by purchased edges. Lu and An~\cite[Sections~7--8]{LA26}
use arborescence packings to analyze their purchases and the cost
of completing them. In our analysis we prune each row while preserving
\emph{undirected} cut capacity for selected terminals. At each
unprotected nonroot vertex we ensure that at least as much capacity
enters as leaves. Summing this balance over suitable sets bounds the
cost of retaining enough capacity for the demands that survive the
purchases. The pruned capacities certify the cost of ordinary growth.
The algorithm need not compute them.

\paragraph{Organization.}
Section~\ref{sec:setup} gives the common growth and routing tools.
Section~\ref{sec:combine} shows how the estimates imply the theorem.
Sections~\ref{sec:centers}--\ref{sec:exterior} analyze the purchases
based on simultaneous flows, and
Sections~\ref{sec:rays}--\ref{sec:matches} handle paths that reuse
capacity. Section~\ref{sec:finish} gives the second rounding and
its analysis. Section~\ref{sec:algorithm} collects the algorithm
and proves its polynomial running time.

\section{Capacities, growth and paths to the roots}\label{sec:setup}

\subsection{The relaxation}

Let $\mathcal G=(V,\mathcal E)$ be a finite undirected graph with edge
costs $c_e\ge0$. The demands form a list $\dem$ of unordered pairs $P_i$
of distinct vertices. Their endpoints are the \emph{terminals}.
A set \emph{separates} a demand if it contains exactly one endpoint.
A feasible forest connects the endpoints of every pair. Write $\OPT$
for its minimum cost. We keep the given pairs, even when some are
redundant for integral feasibility. The LP value can depend on the
representation~\cite[Theorem~1.2]{BGT26}.

Replace each edge by both orientations, each with the cost of the edge.
For $U\subseteq V$, let $\delta U$ be its edge boundary and let
$\out U,\inn U$ be the sets of arcs leaving and entering $U$,
respectively. We write $x(S)=\sum_{a\in S}x_a$. The relaxation studied by
Byrka, Grandoni and Traub~\cite{BGT26} has one \emph{row} for each
root $r\in V$. It buys arc capacities $x^r$ and assigns a
\emph{share} $p_i^r$ of demand $i$ to that row.
\begin{equation*}\label{eq:bcr}
\begin{aligned}
 \min\quad & \sum_r\sum_a c_a x_a^r\\
 \text{subject to}\quad
 &\sum_r p_i^r=1 &&\text{for every }i,\\
 &x^r(\out U)\ge p_i^r &&
   \text{if }r\notin U,\quad U\cap P_i\ne\varnothing,\\
 &x^r_a,p_i^r\ge0 &&\text{for all }r,a,i .
\end{aligned}
\tag{Forest-BCR}
\end{equation*}
The cut constraints include sets containing both endpoints. Equivalently,
by the max-flow min-cut theorem~\cite[Theorem~10.3]{Schrijver03},
each endpoint separately can send $p_i^r$ to $r$
within $x^r$, allowing an empty path at the root. We also call $p_i^r$
the service of $i$ in the row. Different flow tests may each use
the full capacity of the same arc. Writing out all these tests gives
a polynomial-size LP, which we can optimize in polynomial time for
rational costs~\cite[Section~5.10]{Schrijver03}. Every feasible forest gives a feasible
point by orienting each tree toward one of its vertices and assigning
the demands in it to that vertex.

Let $X_e^r$ be the sum of the two capacities of $e$ in row $r$ and
$X_e=\sum_r X_e^r$. Write $B=cX$ for the cost of the supplied point.
The \emph{loads} of a cut are
\[
 q_U^r=X^r(\delta U),\qquad q_U=\sum_r q_U^r .
\]
If $U$ separates $P_i$, the shore opposite $r$ contains an endpoint,
so $q_U^r\ge p_i^r$ and $q_U\ge1$. Thus $X$ covers every demand cut.

We restrict the graph to the support of $X$, contract
zero-cost edges there and discard loops and satisfied demands.
Retain parallel edges and keep roots that coincide as distinct rows
located at the same vertex. Cuts lift to the original graph and a
forest lifts at no additional cost. Reset $B$ to the remaining cost,
at most the initial one. If no demand remains we are done. Otherwise
$B>0$. Distances are shortest-path distances in this graph. We omit
infeasible connections between different components. Positive service
always provides a path to the root.

\subsection{One growth history for all the trials}

Start at time zero with singleton parts. A current part $U$ is
\emph{separating} if it separates some demand. Grow each separating
part and also each nonseparating part with $q_U>1+\sigma$, where
$\sigma=2/5$. The latter rule will bound the load of an inactive
part when we remove capacity in Section~\ref{sec:finish}.
Write $\A(t)$ for the growing, or \emph{active}, parts.
Each active part accumulates price at unit rate. An edge becomes
tight when the sum of the prices of the parts it has crossed reaches
its cost. Merge along all tight edges before advancing time.
An active part always has an edge leaving it, so there are at most
$|V|-1$ merger times. Stop when no part is active, even if the last
demand met earlier. Keep the final partition thereafter. We may
ignore event instants in integrals. In \emph{ordinary growth} only
separating parts grow.

Let $Y_s$ and $K$ denote the total prices of separating and other
active parts, respectively. Write $D_s,D_n$ for the integrals of
$q_U-1$ over the same two classes, summing over parts at each time.
Let $L_0$ be the sum of edge costs left unpaid by growth, weighted
by $X_e$. Charging each edge its prices times its load gives
\begin{equation}\label{eq:slack}
\begin{aligned}
 Y&=\int|\A(t)|\dd t=Y_s+K, & B-Y&=D_s+D_n+L_0,\\
 J&=B-Y_s-D_s=K+D_n+L_0, & K&\le D_n/\sigma .
\end{aligned}
\end{equation}
All these quantities are nonnegative. In particular $J$ is precisely
the LP cost left after paying the loads of the separating parts.

A \emph{purchase} is a connected subgraph. At time $t$ group the
active parts met by each purchase into a block, taking transitive
closure and counting untouched parts as singletons. Write $j(t)$ for
the \emph{rank}, the number of active parts minus the number of blocks.
A connection of $k$ distinct active parts earns rank $k-1$ if considered
alone.

Timed growth has been used for rent-or-buy~\cite{GKPR03} and for
cost sharing in Steiner Forest~\cite{KLS05,KLSZ08}. We adapt the
contraction argument of Gupta and Traub~\cite[Definition~3.4 and
Lemma~3.6]{GT26}. They use deactivation times and consider
\emph{actively connected} sets, whose vertices come together before
or at their first deactivation. Our purchases need not be actively connected,
and we follow the entire LP-dependent activity history. Lu and
An~\cite[Lemma~2.1]{LA26} also allow arbitrary identifications,
using ordinary growth. We give the argument for our setting.

\begin{lemma}[Timed completion]\label{lem:timed}
Given a family of purchases of total cost $c_{\rm buy}$, one can
construct a feasible forest of cost at most
\begin{equation}\label{eq:timed}
                 c_{\rm buy}+2Y-2\int j(t)\dd t .
\end{equation}
\end{lemma}
\begin{proof}
Contract the purchases. Grow prices on the quotient, starting from
zero, activating a part exactly when its lift meets an originally
active part. Merge at tightness, processing events of both histories.
The new partition coarsens the original one at every time. Indeed,
until an original merger edge becomes internal in the new run it
receives price at least whenever either original endpoint part pays,
from the corresponding side. Thus each original merger has taken
place by its original time, inductively also for simultaneous mergers.
At most $|\A(t)|-j(t)$ parts grow. A nongrowing part is a union of
inactive original parts and separates no demand.

At each new merger retain a tree of tight edges joining its constituents.
All demands are met by the end. Prune this merger forest to an
inclusion-minimal feasible subforest on the quotient. At any earlier
time, the retained edges between current parts form a forest, since
we can contract the parts in the \emph{unpruned} forest first.
A nongrowing part cannot have degree one. Its only edge would have
to lie on a demanded path, which would then have exactly one endpoint
in that part. Ignoring isolated vertices, the sum of growing degrees
is therefore at most twice the number of growing parts. Integrate
this inequality, as in Goemans and Williamson~\cite[proof of
Theorem~2.4]{GW95}. Each
retained edge is tight, giving the asserted cost after expanding
purchases and deleting cycles.
\end{proof}

A purchase may be described by walks in the graph with edges viewed
as intervals of their given lengths. If the required contacts are
vertices, we take the union, prune unnecessary branches and suppress
subdivisions before buying. This preserves connectivity of all the
designated vertices and costs at most the sum of the walk lengths.
We only credit connections of designated vertices in such a purchase.

Let $\loc$ be the cheapest actual forest cost from the timed completions
specified below, including completion with no purchases. Then
\[
       t_0=2Y-\loc\ge0
\]
bounds the difference between twice the integrated rank and the
purchase cost in every one of these trials. This convention permits
comparison with an average whenever we can attain the average by a
deterministic choice. We never need to know $t_0$ during the trials.

\subsection{Primary labels and assignment levels}

Let $H_i$ be the first time the two endpoints of $P_i$ meet in a part.
Order the demands by nonincreasing $H_i$, breaking ties once for all
rows. Use indices in this order. The first demand crossing a separating
part $U$ is its \emph{primary} demand $k$. Give each endpoint occurrence
a \emph{label} $v$, live when its demand is primary at that endpoint's
part. Its live times form an initial interval of length $\ell_v\le H_i$.
Indeed, once a demand loses priority to an earlier one, the competing
endpoint stays in the same part and its demand stays separated for
at least as long. Each separating part has one live label. Labels at
the same physical vertex cannot both have positive lifetimes.

At a separating part $U$ with primary $k$, write $f$ for the arc
capacity of row $r$ across the cut toward $r$, and $w$ for the reverse
capacity. Thus $f\ge p_k^r$, including when $U$ contains $r$. Summing
over rows and separating parts and integrating in time, put
\[
 F=\int\sum(f-p_k^r)\dd t,\qquad W=\int\sum w\dd t,\qquad F+W=D_s .
\]
Our total saving in the timed trials satisfies
\begin{equation}\label{eq:budget}
        s:=2B-\loc=t_0+2F+2W+2D_n+2L_0 .
\end{equation}

The order also lets us recover some simultaneous routing. We adapt
the running maxima used by Byrka, Grandoni and Traub~\cite[Section~3,
before Lemma~3.1]{BGT26}. They order terminals in a Steiner Tree
instance. We order demands by nonincreasing meeting time. Equivalently,
each level is assigned to a last-merging demand that reaches it, as
in Lu and An~\cite[Section~2.4]{LA26}. Define
\[
 c_i^r=(p_i^r-\max_{j<i}p_j^r)_+,\qquad
 \theta_i=\sum_r c_i^r,\qquad
 p_*^r(t)=\max_{i:\,H_i>t}p_i^r ,
\]
where an empty maximum is zero and $x_+=\max\{x,0\}$.
Demand $i$ \emph{owns} the interval $(p_i^r-c_i^r,p_i^r]$ in row $r$.
The owners with $H_i>t$ partition $(0,p_*^r(t)]$ by their intervals,
since they come from a prefix of the order. Call these owners live.
An owner can be live even when neither of its labels is live.
For example, with successive shares $1/4,1/8,3/4$, the first and
third demands own $(0,1/4]$ and $(1/4,3/4]$. The third may already
have lost both primary labels to the first demand if they cross
the same two parts. It still owns half a unit until it meets.

\begin{lemma}[Disjoint intervals]\label{lem:levels}
In row $r$ assign finitely many disjoint intervals $(a,b]\subseteq(0,1]$
to endpoints of demands of share at least $b$ in that row. The
assigned endpoints can simultaneously send their interval lengths to
$r$ within $x^r$.
\end{lemma}
\begin{proof}
For a shore avoiding $r$, all intervals assigned there lie below
the capacity leaving the shore, so their lengths sum to at most
that capacity. Inject these amounts from a common source and apply
max-flow min-cut.
\end{proof}

The two distinct parts of a demand attaining $p_*^r(t)>0$ each
have row load at least $p_*^r(t)$. Define
\begin{equation}\label{eq:Z}
\begin{aligned}
 M&=\sum_i 2H_i\theta_i=2\int\sum_r p_*^r(t)\dd t,\\
 E_r(t)&=\sum_{U\text{ separating}}q_U^r-2p_*^r(t)\ \ge0,\\
 Z&=\int\sum_r E_r(t)\dd t=B-J-M .
\end{aligned}
\end{equation}
The maximum ranges over \emph{all} separated demands. The sum in
$E_r(t)$ counts only separating parts, even at the root.

\subsection{The tree of separating prices}

Make the merger history a tree by attaching the final parts to a
common top. Each part contributes a segment whose length is its
\emph{separating} time, with zero lengths contracted. A vertex maps
to the start of its singleton segment. Map each edge from either end
at unit speed toward the lowest common ancestor of its endpoint
images, collapsing any length left over there. The two distances fit
because their sum is exactly the separating price paid on the edge.
Thus the map is continuous and does not increase lengths.
Lu and An~\cite[Section~2.2]{LA26} map edges at constant speed to
the tree of ordinary growth. We retain only separating prices
and place the unused length at the lowest common ancestor.

A regular location on a positive segment specifies a separating part
at a time $t$ between events. Removing the location separates precisely
the vertices of this part from the others. We omit the finitely many
exceptional locations throughout integrations. Each edge crossing this
cut has its own physical point mapping to the location, called a
\emph{port}. A physical walk projects to a walk containing the entire
tree geodesic between its endpoints. In particular, it crosses each
regular interior location of that geodesic in the required direction at
least once. To join two walks at such a crossing, the ports must agree.

Fix a row and let $\phi$ be tree distance to the image of its root.
On the geodesic from a vertex to the root, the initial ascent through
parts of that vertex has length up to any location at most its clock
time. On the descent through root parts, the remaining length is at
most the clock time there. For an oriented walk or portion of a walk
define its \emph{directed excess} as its length minus the drop in
$\phi$. This quantity is additive and nonnegative. Its rate on an
arc $a$ is zero toward the root image, two away from it and one on
collapsed portions. Writing $e^r(a)$ for the total, we obtain
\begin{equation}\label{eq:excess}
             \sum_{r,a}x_a^r e^r(a)=2W+J=:\ex .
\end{equation}
Indeed, the reverse traversals pay twice their separating prices,
and the collapsed portions have weighted length $J$ by \eqref{eq:slack}.

\subsection{Two simultaneous path lists}

For an owner $i$ in row $r$, let $R(t)$ be the root part.
Choose $A_i$ to be an endpoint outside $R(t)$ throughout $t<H_i$,
and call the other $B_i$. Such a choice exists by nesting.
Let $h_i$ be the first time $B_i$ belongs to the root part, capped
at $H_i$. Write $d(t)$ for the total time up to $t$ during which
the root part separates a demand. Put
\[
 D_i^r=d(h_i),\qquad D=\sum_{r,i} c_i^rD_i^r .
\]
This measures time with three distinct separating parts, those of
the endpoints and that of the root. When a path pair is bought
separately, both paths pay to enter the third part.

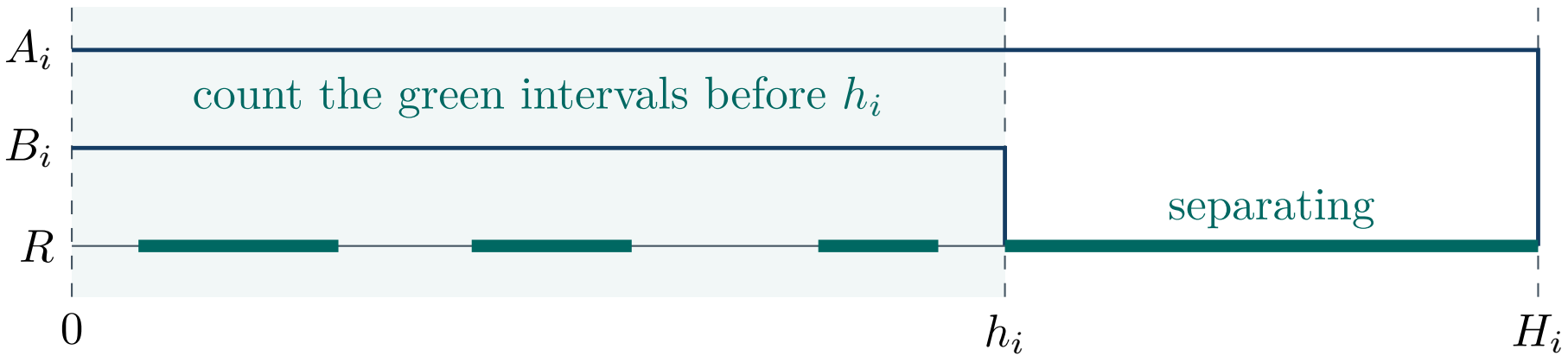
\begin{figure}[tbp]
\centering
\begin{tikzpicture}[x=1.02cm,y=.75cm]
\fill[pine!5] (0,-.52) rectangle (7,2.44);
\foreach \x/\lab in {0/0,7/h_i,11/H_i}{
\draw[dashed,grayink] (\x,-.52)--(\x,2.44);
\node[below] at (\x,-.52) {$\lab$};}
\draw[link] (0,2)--(11,2)--(11,0);
\draw[link] (0,1)--(7,1)--(7,0);
\draw[grayink] (0,0)--(11,0);
\foreach \u/\v in {0.5/2,3/4.2,5.6/6.5,7/11}
  \draw[pine,line width=2.7pt] (\u,0)--(\v,0);
\node[left] at (0,2) {$A_i$};
\node[left] at (0,1) {$B_i$};
\node[left] at (0,0) {$R$};
\node[pine,above] at (9,0) {separating};
\node[pine] at (3.5,1.52) {count the green intervals before $h_i$};
\end{tikzpicture}
\caption{The parts of the two endpoints and the root when $h_i<H_i$.
The total length of the green intervals in the shaded region is $D_i^r$.
Once $B_i$ joins the root, the root part separates the pair until $H_i$.}
\label{fig:rootclock}
\end{figure}

In each row use Lemma~\ref{lem:levels} to route the lengths $c_i^r$
from all $A_i$ simultaneously, then independently from all $B_i$.
Decompose both flows into weighted simple paths, including empty paths
when necessary. Pair equal masses for each owner by splitting intervals.
Fix these paths and their pairing now. We may compare other pairings
for cost estimates that depend only on the two marginals.

At a separating location with primary $k$, count the following masses
in row $r$, weighting each owner by $c_i^r$.
\begin{itemize}
\item For $N$, count live owners $i\ne k$ crossing this part.
\item For $E$, only at the root part, count live owners $i>k$ with
both endpoints outside this part.
\end{itemize}
Use $N,E$ for the totals integrated over locations and summed over
rows. In particular $N$ counts nonprimary endpoint occurrences.
The time counted in $E$ will be omitted when we credit connections
to the root in Section~\ref{sec:centers}.

\begin{lemma}[Cost of the owner paths]\label{lem:owner}
Each path pair for $i$ in row $r$ costs
\begin{equation}\label{eq:owner}
                        2H_i+2D_i^r+\gamma,\qquad \gamma\ge0 .
\end{equation}
With $\Gamma$ the sum of $\gamma$ with path weights, we have
\begin{equation}\label{eq:pathcost}
                       \Gamma+2N+2E\le 2F+2\ex .
\end{equation}
If $d_i$ is the shortest distance between the two endpoints of $P_i$, then
\begin{equation}\label{eq:separate}
           d_i\ge2H_i,\qquad
           S:=\sum_i\theta_i(d_i-2H_i)\le2D+\Gamma .
\end{equation}
\end{lemma}
\begin{proof}
Count the separating cuts distinguishing each endpoint from the
root before $H_i$. The two geodesics pay $H_i+d(H_i)$ and
$h_i+d(h_i)$ respectively. Since the root part separates $P_i$
throughout $(h_i,H_i)$, these sum to $2H_i+2D_i^r$
(Figure~\ref{fig:rootclock}). What remains is the post-meeting
geodesic length and the directed excess of both paths.

At one separating location with primary $k$ consider the owners
that have already met and whose endpoints lie on the side opposite
the root. These pay twice their mass in post-meeting length per unit
time. They have index greater than $k$ since $k$ is still separated.
They and the two lists defining $N,E$ are disjoint. Every index in
these lists exceeds $k$, and every listed owner has an endpoint
opposite the root. Hence their intervals all lie in $(p_k^r,f]$.
Their total length is at most $f-p_k^r$. Integrating gives at most
$2F$ for the post-meeting lengths plus $2N+2E$. The directed excesses
cost at most $2\ex$ since we used the capacities in two lists.
Finally, the tree distance between the endpoints is $2H_i$.
Concatenating the paths via the root and averaging gives the other
inequality in \eqref{eq:separate}.
\end{proof}

\section{How the bounds fit together}\label{sec:combine}

The algorithm returns the cheaper of two forests. The first is the
best of our timed completions, of cost $\loc=2B-s$. The second, of
cost $\pair$, connects selected pairs directly and runs ordinary
growth after contracting the connections. We compare the two costs
directly. Appendix~\ref{sec:notation} collects the notation.

\begin{theorem}[Stability and completion]\label{thm:stability}
On the reduced instance the trials satisfy
\[
           Z\le15951s,\qquad B-M\le15953s,\qquad \pair\le B+114846s .
\]
\end{theorem}

\begin{proof}[Proof of Theorem~\ref{thm:main} given Theorem~\ref{thm:stability}]
The smaller cost is at most the weighted average
\[
 \op:=\min\{\loc,\pair\}\le
 \frac{114846(2B-s)+B+114846s}{114847}
       =\left(2-\frac1{114847}\right)B .
\]
The result survives lifting. So do the bounds on $B-M$ and $\pair$,
since restoring discarded cost increases $s$ by twice the increase in $B$.
Section~\ref{sec:algorithm} gives the implementation. For real data the cost inequality follows
also by approximation. On a fixed graph, rational feasible points
are dense in the rational polyhedron \eqref{eq:bcr}. Approximate the
nonnegative costs as well and pass to a subsequence returning the same
forest, of which there are only finitely many.
\end{proof}

\subsection{Four quantities controlled by timed completion}

One might try to bound $Z$ by charging the third largest contribution
in each row to a profitable purchase. This would miss the multiplicity
in Figure~\ref{fig:star}. We first bound a maximum, then use that
bound to estimate two different sums. Here is the role of each quantity.

\begin{description}[style=nextline]
\item[$D$ \normalfont(Section~\ref{sec:centers}).]
The cost of the owner paths can be large if both paths must enter a
separate growing root part. Sharing the last portion of two paths
would save this cost. The paths that can share it may belong to
different demands. We let some demands buy paths as centers for others.

\item[$P$ \normalfont(Section~\ref{sec:width}).]
At each row and time take the largest level at which a live label
belongs to a demand other than the owner of the level. Integrate and
sum over rows. We connect a third label to the owner's endpoints.
Grouping levels geometrically lets us do this even if the owner
itself has only a tiny increment of service.

\item[$G$ \normalfont(Section~\ref{sec:exterior}).]
For the final completion we need a cut enclosing many parts away from
the root. We bound the flow they can send \emph{simultaneously}, with
each source weighted by its duration. A second choice of centers
controls this flow. A minimum cut will give the required shore.

\item[$T$ \normalfont(Sections~\ref{sec:rays}--\ref{sec:matches}).]
To bound $Z$ we need the sum of \emph{individual} services, even when
their flows cannot coexist. The services left after removing large
increases of the running maximum, integrated over suitable label
lifetimes, give $T$. We construct short paths for these labels and
join them in groups. Here $P$ pays for losses that occur just once
per level, while a saving proportional to $T$ pays for the repeated
uses of that level.
\end{description}

\begin{table}[tbp]\centering
\caption{Parameter choices. All terminating decimals are exact.
The derived constants are repeated where they enter the proof.}
\label{tab:parameters}
\small
\begin{tabular}{@{}ll@{}}
\toprule
Growth and completion & $\sigma=2/5,\quad C=4/(1-\sigma)=20/3,\quad b_p=1/C,\quad \delta=b_p/2$\\
Centers & $p=1/12,\quad q=p(1-p)(1-p/2),\quad h=1/55,\quad h_G=1/4$\\
Packing and groups & $A=1.985,\quad\lambda=1.4,\quad\mu=\lambda/(\lambda-1),\quad g=25,\quad\alpha=.001$\\
Restoration & $\varepsilon=.188,\quad b=.306,\quad y=.19,\quad B'=1.3,\quad a=1+\varepsilon,\quad\beta=a+b$\\
Overlaps & $n=10,\quad K_*=(n+3)/\varepsilon,\quad R_0=2/[n(A-1-b)],\quad\Omega=\varepsilon+\beta/A$\\
Net credit & $c_*=1-\varepsilon/2-R_0\Omega,\quad\Lambda=(c_*+B')/b,\quad\chi=c_*-5\alpha-y$\\
\bottomrule
\end{tabular}
\end{table}

\subsection{The numerical implication}

Table~\ref{tab:parameters} fixes the parameters. The choice of $A$
leaves a margin $2-A$ when we buy connections and delete labels.
A wider search window $\varepsilon$ helps find matches but makes the
paths longer. We take the largest width allowed by $5a+2\le4A$ in
Lemma~\ref{lem:winners}. The two discounts in Section~\ref{sec:restore}
give the following cost multiplier, with $k=K_*/\Lambda$ and
$\zeta=y/(a\Lambda)$,
\[
 \begin{aligned}
 p_T&=\frac{(A-B')(B'-1)}{B'(B'+2)},&
 p_F&=\min_{t\in\{0,\varepsilon+b/2\}}
      \frac{\zeta(A-\beta+t)}{(2+\zeta)(\beta-t)+kt},\\
 Q&=\frac{\Lambda(1+\zeta)}{p_F}+\frac{K_*}{p_T}.
 \end{aligned}
\]
Direct substitution gives $6+R_0<\Lambda$, $.43393<\chi<.43394$,
$0<p_T,p_F<1$ and $3304<Q<3305$.

\begin{proof}[Proof of Theorem~\ref{thm:stability}]
Use the common growth history and the surviving labels after all
deletions. Put $L=t_0/(2-A)$. We collect the inequalities here so the
calculation can be checked independently of the constructions.
Propositions~\ref{prop:D}, \ref{prop:P} and~\ref{prop:G} give
\begin{align*}
 (1-h/2)D &\le t_0/q+F/h+2(1+p/q)(F+\ex),\\
 (1-h/2)P &\le \tfrac{161}{60}(\tfrac32t_0+5\ex+F/h)+3(F+D),\\
 (2A-3-3h_G/2)(G-L)&\le t_0/q+2(p/q)(D+F+\ex)+3\ex\\
                    &\qquad+2(A+1)P+(F+2P)/h_G .
\end{align*}
Here $\log 5<161/100$ follows by summing the exponential series at
$161/100$ through degree eleven.

Put $E_*=\ex+A\lambda P$ and $M_*=2D+2F+2\ex+6t_0$.
Proposition~\ref{prop:ray} and Lemma~\ref{lem:rays} give
\begin{align*}
 \chi T&\le t_0/\alpha+9(D+F)+(52+Q)\ex\\
       &\qquad +(4\lambda+2K_*\mu/\lambda^{g-1})P
                   +K_*(F+L)+4E_*+M_*,\\
 Z&\le T+L+8.4P+D_s .
\end{align*}
Finally Proposition~\ref{prop:pair} gives
\[
 \pair-B\le -J-D_s+
 C\big[2D+3F+2\ex+Z+\tfrac52P+G+(4C+10)D_s+2J\big].
\]
Substitute in the displayed order using $D_s=F+W$, $\ex=2W+J$ and
$J\le(7/2)D_n+L_0$ from~\eqref{eq:slack}. This last substitution is
valid also in the final bound since the net coefficient of $J$ is
positive. Each upper bound is now a linear form in the five nonnegative
terms of~\eqref{eq:budget}. The following are their coefficients,
rounded up for display only.
\begin{center}
\begin{tabular}{@{}lrrrrrr@{}}
\toprule
Term & $D$ & $P$ & $G$ & $T$ & $Z$ & $\pair-B$\\
\midrule
$t_0$  &14&46&1218&15072&15523&112551\\
$2F$   &30&167&4030&7324&8724&88326\\
$2W$   &5&27&651&8892&9116&65739\\
$2D_n$ &8&47&1138&15560&15951&114846\\
$2L_0$ &3&14&326&4446&4558&32814\\
\bottomrule
\end{tabular}
\end{center}
For example, the fourth row starts with $D_n=1/2$, the other four
inputs zero, and $J=\ex=7/4$ in the upper bounds. Taking the maximum
in each of the last two columns gives the bounds on $Z$ and $\pair$.
Finally $B-M=Z+J$ and $J\le(7/4)s$ by \eqref{eq:budget}.
\end{proof}

\section{Local purchases and a common suffix}\label{sec:centers}

We use two ways of choosing purchases. In the first, buying a path
allows many other terminals to connect to it. In the second, each
purchase connects just three terminals, and we keep the purchases
disjoint in their demands. In either case a \emph{score} is a lower
bound on twice the integrated rank minus the sum of the purchase
costs. By Lemma~\ref{lem:timed}, $t_0$ bounds every score attained
by a trial followed by timed completion.

\subsection{Two selection rules}

Give each demand a finite list of options called \emph{centers},
with nonnegative weights $\omega_c$ totaling at most one per demand.
Independently for each demand choose at most one center, choosing
$c$ with probability $p\omega_c$, where $p=1/12$. The score includes
a fixed contribution for each chosen center. A demand with no center
chosen from its list can make one or more attachment decisions.
For each decision use the greatest positive gain $g_c$ offered by a
chosen center of another demand, or zero if none is positive.
The available centers and gains can differ between decisions.

\begin{lemma}[Center selection]\label{lem:centers}
Suppose the center contributions and attachment gains add to a valid
score for every outcome. We can attain at least the expected score
deterministically in polynomial time given the lists of contributions
and gains. For each attachment decision and any weights
$0\le m_c\le\omega_c$ on its available centers with $\sum_c m_c\le1$,
the expected contribution of the decision is at least
\[
             q\sum_c m_c(g_c)_+,\qquad q=p(1-p)(1-p/2).
\]
This includes the requirement that the attaching demand be unchosen.
\end{lemma}

\begin{proof}
Fix a positive threshold and let $M'$ be the total $m_c$ of centers
offering at least this much. Thin their selection events independently
to marginal probabilities $pm_c$. Events on the same list are
exclusive. Events on different lists are independent. The first two
terms of inclusion--exclusion lower bound the probability of some
qualifying selection by
$pM'-p^2(M')^2/2\ge p(1-p/2)M'$. Independently, the attaching
demand is unchosen with probability at least $1-p$. Integrating over
the threshold proves the bound.

For the actual maximum one can compute threshold probabilities exactly,
by multiplying the probabilities of no qualifying selection across
lists. Sorting the gains leaves only finitely many intervals to sum.
This also computes conditional expectations with any subset of the
lists fixed. Fix one list at a time without decreasing the conditional
expectation of the total score.
\end{proof}

The second rule tests all triples consisting of both labels of one
demand and one label of another. If $k(t)$ of the three labels are
live at time $t$, assign the triple profit
\[
       2\int (k(t)-1)_+\dd t
       -\text{minimum cost of connecting the three vertices}.
\]
Omit disconnected triples. Repeatedly take a triple of greatest
positive profit and discard all triples sharing either of its demands.
Use one timed completion for the selected connections.

\begin{lemma}[Triple selection]\label{lem:triples}
For any nonnegatively weighted collection of triples as above, with
total incident weight at most $b'$ per demand, the weighted profit
is at most $2b't_0$. This holds also if a specific, possibly more
expensive, connection is used to evaluate each profit.
\end{lemma}

\begin{proof}
The minimum cost is the minimum over vertices of the sum of the three
distances to that vertex. Three shortest paths prove one direction.
For the other, take the branch vertex of a tree connecting the three
terminals, possibly a terminal itself. This argument allows repeated
vertices. For a connection using interior points of edges we can first
prune nondesignated leaves and suppress subdivision points.

The live labels of the selected triples occupy distinct separating
parts. Thus the rank credits add even if the connections intersect,
and the sum of the selected profits is at most $t_0$. Each greedy
choice removes at most $2b'$ weight of comparison triples of no greater
profit, including any copies of the chosen triple. Every remaining
profit is nonpositive.
\end{proof}

\subsection{Matching paths at a port}\label{subsec:port}

We will compare these two trials with paths that meet in the interior
of edges. At a regular point of the price tree, two lists of paths
crossing toward the root may each fit in the directed capacities of
the row, even if together they exceed those capacities. At each port,
lay out the path weights of each list consecutively starting at zero.
Match the overlapping intervals by splitting path weights as needed.
If the port has capacity $x$ and the lists have weights $a',b'\le x$,
then the unmatched weight of the first list is
$(a'-b')_+\le x-b'$. Summing over ports bounds this loss by $f$
minus the total weight of the second list. A match at a port gives
a common \emph{physical} point. In particular either path can connect
to the other by buying just its prefix to the crossing.

When a path to $r$ offers a crossing on the tree geodesic from its
start to $r$, use its first crossing toward $r$. If the geodesic
distance traveled to this point is $z$, the physical prefix costs at
most $z$ plus the directed excess of the whole path, by additivity.
We fix orders on all lists when matching. On open subsegments between
the finitely many changes of crossing edges and lists the matches are
then constant in path weights.

\subsection{Connecting both endpoints to the root}

During the time counted by $D_i^r$, paths from both endpoints of
$i$ must enter the separating root part. If they use the same port,
we can save one suffix. If the ports differ, the path from $B_i$
may instead meet the path from $A_j$ of another owner. Center
selection lets us exploit both possibilities.

\begin{proposition}[Separating root part]\label{prop:D}
With $h=1/55$, the trial using the original $A$ paths as centers gives
\begin{equation}\label{eq:D}
       (1-h/2)D
       \le t_0/q+F/h+2(1+p/q)(F+\ex).
\end{equation}
\end{proposition}

\begin{proof}
Let $n_i$ and $e_i'$ be the integrated nonprimary endpoint count
and omitted root time for owner $i$ per unit of its weight in this row,
so their weighted sums are $N$ and $E$, respectively. We suppress
row dependence where it is clear. Credit a connection of both
endpoints of $i$ to $r$ by
\[
                    w_i^r=2H_i+2D_i^r-2n_i-2e_i'.
\]
We first show that the credits sum to at most twice the integrated
rank whenever each demand is used in at most one row.

Fix a time. For each such demand with $H_i>t$, give each nonprimary
endpoint occurrence a private copy of its part. With the copies,
the edges joining the two endpoint designations of each demand form
a matching. Contract these edges. For each current contribution to
$D_i^r$ draw an arrow from the contracted pair to the actual root part
unless the contribution is omitted in $E$. The root part is separating
and contains neither endpoint. If its primary demand is $k$, we have
$k\ne i$, and the omission rule removes exactly the case $i>k$.
Thus the arrow ends at a strictly later pair or at a sink, since
only a selected primary can use the actual part in a pair edge.
There is no directed cycle and each pair has outdegree at most one.
An undirected cycle would force a directed cycle, so the arrows form
a forest. The pair edges and retained arrows therefore each give one
unit of rank before identifying copies. Each identification loses at
most one unit. All connections after identification hold in the
purchased networks, proving the credit bound by integration.

\paragraph{The trial.}
Each original $A_i$-path $c$ is a center of demand $i$ in its row,
with its path weight. These weights sum to $\theta_i\le1$ over rows.
Buy a chosen path and a shortest link from $B_i$ to it. Its contribution
is $w_i^r$ less these costs. An unchosen demand $i$ makes one decision
among chosen paths $c$ of other demands in rows with $c_i^r>0$.
Join $A_i$ to $r$ and $B_i$ to $c$ by shortest paths for gain
\[
                   w_i^r-d(A_i,r)-d(B_i,c),
\]
where $d$ between physical objects denotes shortest distance.
Treat each chosen center with all its links and attachments as one
purchase. The center reaches $r$, so this purchase is connected
and the credit bound applies.

\paragraph{Witnesses for suffix savings.}
At a separating root location of time $t$ match the first entries
of the $B_i$ paths with $h_i>t$ to those of the $A_j$ paths with
$H_j>t$. Both lists fit separately in the directed capacities.
The latter list has total weight $p_*^r(t)$ since all its starts
are outside the root part. Thus the unmatched $B$ weight is at most
$f-p_*^r(t)\le f-p_k^r$, with $k$ the primary of the root part.
The suffix of a matched $B$ path costs at least $z=d(t)$, the
remaining tree distance to $r$ along the separating root segments.

For each $i,r$ with $D_i^r>0$, average its $B$ matches over $z$
uniform in $[(1-h)D_i^r,D_i^r]$. This samples locations with $t<h_i$,
up to endpoints, with $\dd z=\dd t$ on the separating segments.
Let $V$ denote the total matched mass weighted by $z$ with this
averaging. Then
\[
                      V\ge(1-h/2)D-F/h .
\]
Indeed, before omissions we get the first term on the right, and
$z/(hD_i^r)\le1/h$ bounds the loss per unit unmatched at a location.
For a fixed demand $i$ each center and each $B_i$ path is used to
at most its own weight at any sampled position, hence also on average.
The total witness weight for $i$ is at most $\theta_i$.

\paragraph{Two cost comparisons.}
Split $V=V_s+V_c$ into matches to the same and to other demands.
Write $C_0=\Gamma+2N+2E$. For the first comparison, at a sampled
position for $i$ complete the same-demand matches to a coupling
of its two path lists. Use any coupling when $D_i^r=0$. Each center's
shortest link costs at most the paired $B_i$ path cost, less $z$ on
a match. By \eqref{eq:owner}, the expected contribution of the chosen
centers is at least $p(V_s-C_0)$. These couplings only compare costs.
The sum of $\gamma$ is unchanged since its two path contributions
are additive, and the original pairings remain fixed.

For the other matches, compare each matched $B_i$ portion with an
equal portion of its own $A_i$ list, without repetition within this
comparison. A shortest path to the root costs at most this $A_i$
path, and the link to the other center saves at least $z$ on the
$B_i$ path. Thus the gain is at least $z-\gamma-2n_i-2e_i'$.
The deductions are nonnegative and total at most $C_0$ with the
witness weights. Lemma~\ref{lem:centers} gives an expected attachment
contribution at least $q(V_c-C_0)$. Consequently
\[
         t_0\ge p(V_s-C_0)+q(V_c-C_0)\ge qV-(p+q)C_0.
\]
Substitute the bound on $V$ and $C_0\le2F+2\ex$ from
\eqref{eq:pathcost}.
\end{proof}

\section{The width of a third endpoint}\label{sec:width}

In a row $r$, fix a level $0<u\le\max_i p_i$ and let $j(u)$ be the
first demand with $p_j\ge u$, suppressing the row superscript.
This is the owner of $u$. Its two endpoints can account for two
parts of service at least $u$. We ask how long a live label of
\emph{another} demand of service at least $u$ can persist.
Let $L_r(u)$ be the longest lifetime of such a label, or zero if
none exists. Extend it by zero above the largest service. Then
\[
 P_r(t)=\max_{\substack{v\text{ live}\\ v\in P_i}}
             \min\{p_i,\max_{k<i}p_k\},
 \qquad
 P=\sum_r\int P_r(t)\dd t=\sum_r\int L_r(u)\dd u .
\]
Indeed, $P_r(t)\ge u$ requires a live label of service at least $u$
whose demand has an earlier rival of service at least $u$. Since
$j(u)$ precedes every other such demand, this is equivalent to
$L_r(u)>t$ up to endpoints. In particular $P_r$ is nonincreasing.

\begin{proposition}[Width]\label{prop:P}
The greedy trial of Lemma~\ref{lem:triples} gives
\begin{equation}\label{eq:P}
   (1-h/2)P\le
   \frac{5\log 5}{3}\left(\frac32t_0+5\ex+F/h\right)+3(F+D).
\end{equation}
\end{proposition}

For each level we would like to connect a longest-lived third label,
called the \emph{child}, to the two owner paths after buying about
$L_r(u)$ units of a child path. The child's doubled rank credit can
then pay for this prefix with room to spare. The difficulty is that
the owner's increment $c_j$ can be tiny compared with $u$. To make
the comparison useful we need a constant fraction of $u$ in paths
from \emph{each} owner endpoint, even if the same owner is used at
many levels.

\begin{proof}
At level $u$ call a separating location with primary $k$ bad if
$p_k<u\le f$. Let $b_r(u)$ be the total length of such locations
in row $r$. By definition, $\sum_r\int_0^\infty b_r(u)\dd u=F$.

\paragraph{Five path lists.}
Fix a shift $\xi\in[0,1)$ and a finite consecutive range of integers
$m$. In each row retain levels $u=5^{m+\xi}$ up to its largest
service. Put
\[
                   b_0=1/5,\quad a_0=1-b_0,\quad
                   \rho=a_0-b_0=3/5 .
\]
For each retained level with $L_r(u)>0$ fix a child attaining it.
Route $a_0u$ from each such child to $r$, simultaneously in one
copy of $x^r$. The intervals $(b_0u,u]$ are disjoint, even if
the same label is used at several levels. Hence on a shore avoiding
$r$ the injected amounts sum to at most the greatest service of the
sources there. The cut inequalities suffice for this routing.

As the level increases, the first qualifying index can only increase
or stay fixed. Color consecutive blocks of equal $j(u)$ alternately,
including blocks with no child.
Write $u_j$ for the lowest sampled level in the block of $j$.
Within each color the intervals
\[
                              (b_0u_j,p_j]
\]
are disjoint. Indeed, for two blocks of the same color with the
second owned by $j$, the level $b_0u_j$ just below the second
block belongs to an intervening block. The first owner has service
strictly below $b_0u_j$, or it would still have priority there.
See Figure~\ref{fig:blocks}.
By the same cut argument, for each color route $p_j-b_0u_j$
simultaneously from the $A_j$ endpoints and separately from the
$B_j$ endpoints. These four lists and the child list, split into
weighted paths, use at most $5\ex$ in directed excess over all rows.
All five lists are auxiliary to this proof.

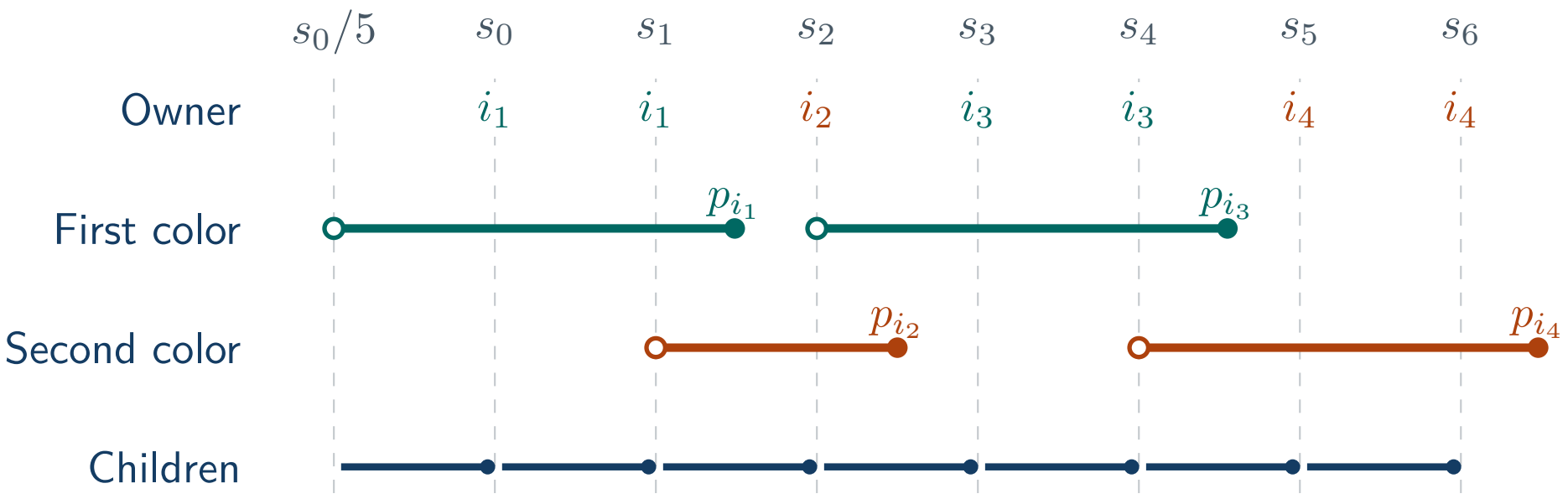
\begin{figure}[tb]
\centering
\begin{tikzpicture}[x=1.27cm,y=.94cm]
  \foreach \x in {-1,...,6}{
    \draw[grayink!32,dashed] (\x,-.22)--(\x,3.33);
  }
  \foreach \x in {0,...,6}
    \node[grayink] at (\x,3.65) {$s_{\x}$};
  \node[grayink] at (-1,3.65) {$s_0/5$};
  \foreach \y/\name in {3/Owner,2/First color,1/Second color,0/Children}
    \node[tag,anchor=east] at (-1.47,\y) {\name};
  \foreach \x/\i/\col in {0/1/pine,1/1/pine,2/2/rust,3/3/pine,4/3/pine,5/4/rust,6/4/rust}
    \node[fill=white,inner sep=2pt,text=\col] at (\x,3) {$i_{\i}$};
  \foreach \lft/\rgt/\y/\i/\col in {-1/1.49/2/1/pine,1/2.5/1/2/rust,2/4.55/2/3/pine,4/6.48/1/4/rust}{
    \draw[\col,line width=1.9pt] (\lft,\y)--(\rgt,\y);
    \draw[\col,fill=white,line width=1pt] (\lft,\y) circle (2.1pt);
    \fill[\col] (\rgt,\y) circle (2.3pt) node[above=2pt,inner sep=0pt] {$p_{i_{\i}}$};
  }
  \foreach \x in {0,...,6}{
    \draw[link,line width=1.6pt] (\x-1+.045,0)--(\x-.045,0);
    \fill[blueink] (\x-.045,0) circle (1.7pt);
  }
\end{tikzpicture}
\caption{Sampled levels $s_0,\ldots,s_6$ on a logarithmic axis,
with $s_{m+1}=5s_m$. Owner $i_3$ can use the interval starting at
$s_2$, even though it overlaps the interval of $i_2$. The intervening
level at $s_2$ ensures $p_{i_1}<s_2$, so the two first-color
intervals are disjoint.}
\label{fig:blocks}
\end{figure}

\paragraph{Where to meet the owner.}
Fix a sampled level $u$ with a child, $j=j(u)$, and $l=L_r(u)$.
By the demand order, $l\le H_j$. Skip the first $l$ units of the
child's tree route to $r$, or stop at $r$ if the route is shorter.
On the remainder, use only locations where $j$ is primary. In a
nonroot part take the list from the endpoint of $j$ in that part.
In a root part take the $A_j$ list. In each case every path on
the indicated list must cross toward $r$.

The total length omitted on the remainder is at most
$b_r(u)+D_j^r$. To see this, $f\ge u$ everywhere on the route by
the child's service. At a location of clock time $t\ge l$, any
primary of service at least $u$ must be $j$, by maximality of $l$.
This covers the entire remaining ascent since the elapsed tree
length is at most $t$. On the descent with $t<l\le H_j$, the root
part either contains an endpoint of $j$ or contains neither.
In the first case $j$ crosses the part, so a primary of service at
least $u$ is again $j$ by priority. In the second case the location
counts toward $D_j^r$.

Index the usable locations by length $z\in[0,l]$, continuing at the
physical root if they run out. The child prefix to the first forward
crossing, or the whole child path for a direct contact at $r$, costs
at most
\[
                      l+z+b_r(u)+D_j^r+e_{\rm child},
\]
where $e_{\rm child}$ is the path's directed excess.

\paragraph{Capacity at a location.}
Match all child paths offering at a common location to its one
indicated owner list by the port rule of
Section~\ref{subsec:port}. The coordinates $z$ of that location
can differ across levels. All the child traffic fits together in
one copy of the directed capacity, and the owner list supplies
$p_j-b_0u_j$. If $a_u(z)$ is the unmatched weight of level $u$,
the sum over levels at the location is at most $f-p_j+b_0u_j$.
Set
\[
              \delta_u(z)=(a_u(z)-b_0u_j)_+ ,
\]
using zero at direct contacts. The sum of the positive parts at
the location is at most $(\sum_u a_u(z_u)-b_0u_j)_+\le f-p_j$,
where $z_u$ denotes the coordinate for level $u$. Thus
\[
                     \sum_{r,u}\int_0^l\delta_u(z)\dd z\le F.
\]
Indeed the change from usable length to location has slope one on
each usable segment. Here and below $l$ in a sum denotes $L_r(u)$.

\paragraph{Capacity over all levels of one owner.}
Take a common offset $v\in[0,h]$ and use $z=vl$ at each level,
ignoring the finitely many offsets at segment boundaries.
Process the levels of each owner in increasing order. Earlier levels
have consumed at most
\[
                   a_0\sum_{u_j\le w<u} w=b_0(u-u_j)
\]
of either endpoint list, with the sum over sampled levels. Discard
matches to already used pieces of the indicated list. At least
\[
       a_0u-b_0u_j-\delta_u(z)-b_0(u-u_j)=\rho u-\delta_u(z)
\]
mass remains matched. Keep exactly $(\rho u-\delta_u(z))_+$ and
complete each match with a fresh path piece of the other endpoint.
Indeed each list has at least $p_j-b_0u\ge a_0u$ unused mass before
this step. For a direct contact use both lists freely up to the same
target. Each triple now connects via the child prefix and the two
full owner paths, and no path weight in any list is charged twice.

\paragraph{Profit of a triple.}
Let $\ell_A,\ell_B$ denote the original lifetimes of the two owner
labels. The three lifetimes are initial intervals of length at most
$H_j$, so their doubled rank in the triple test is at least
$2(\ell_A+\ell_B+l-H_j)$. Write $\mathrm{post}$ for the two
post-meeting geodesic lengths of the owner paths combined. We claim
\[
               2(2H_j-\ell_A-\ell_B)+\mathrm{post}\le2b_r(u).
\]
Before meeting, each endpoint of $j$ that has lost its label is in
a part with an earlier primary. These parts are distinct. After
meeting, each required geodesic location separates both endpoints
from $r$ and has an earlier primary, since that primary is still
separated. In either case the primary service is below $u$ by the
definition of $j(u)$, whereas $f\ge p_j\ge u$. Thus all these
locations are bad and each is counted at most twice.

Subtract the cost of the owner paths, namely $2H_j+2D_j^r+
\mathrm{post}$ plus their two excesses, and the child prefix bound.
The profit is at least
\[
                 l-z-3(b_r(u)+D_j^r)
                 -e_{\rm child}-e_A-e_B .
\]
At a level each demand has at most one role, of weight at most
$\rho u$. All its levels are bounded by its service. Thus its
incident weight across rows is at most
$\sum_r \rho p_i^r/(1-b_0)=3/4$. Lemma~\ref{lem:triples} bounds
the weighted profit by $3t_0/2$.

\paragraph{Averaging.}
Average first over uniform $v\in[0,h]$. The $l-z$ term loses at
most $F/h$ from the deficits, since $(l-z)/(hl)\le1/h$ on a
positive-length window. Bounding the negative terms with the full
weights $\rho u$ and the five lists gives
\[
  \rho(1-h/2)\sum_{r,u} uL_r(u)
   \le \frac32t_0+5\ex+F/h+
                  3\rho\sum_{r,u}u\bigl(b_r(u)+D_{j(u)}^r\bigr).
\]
The rightmost sum may include levels without a child. This inequality
now involves only the sampled levels. Average $\xi$ uniformly on
$[0,1)$, using $\dd u=(\log 5)u\dd \xi$ for each $m$, and exhaust
the integer levels by increasing finite ranges. The left sum tends
in expectation to $P/\log 5$. The last sum is bounded in expectation
by $(F+D)/\log 5$, since the levels with $j(u)=j$ form precisely
the owner's increment interval before sampling. Substituting
$\rho=3/5$ proves \eqref{eq:P}.
\end{proof}

\section{Simultaneous flow outside the root part}\label{sec:exterior}

For the completion in Section~\ref{sec:finish} we will need a shore
away from $r$ containing many specified parts. Summing their individual
loads would pay again for capacities they share on the way to $r$.
Instead we will use a minimum cut for a simultaneous flow. To bound
the resulting charge, we first arrange that the relevant labels
are usually far from $r$, then use their paths to find attachments
to centers.

\subsection{Deleting labels by purchasing a connection}

The following rule applies to every test of a connected network
with a designated set of labels in this and subsequent sections.
Keep a list of surviving labels, initially all labels of positive
lifetime, ordered by nonincreasing $\ell_v$ with a fixed tie order.
Put $A=1.985$. On testing a network $N'$ through a nonempty set $I$
of surviving labels, let $h'$ be the first of $I$. If
\[
                    c(N')<A\sum_{v\in I\setminus\{h'\}}\ell_v ,
\]
retain the network as a purchase, delete the labels of $I$ except
$h'$, and restart the tests that depend on the survivors. The
clock and primary labels never change. The tests may use interior
points of edges. Prune and suppress subdivisions as in the triple
test to keep a connection of the designated vertices. Include the
timed completion of all retained purchases as one trial.

\begin{lemma}[Packing on the tested networks]\label{lem:packing}
The sum of $\ell_v$ over deleted labels is at most
$L=t_0/(2-A)$. On termination, for each tested network through
its designated surviving labels and any $0\le l_v\le\ell_v$,
\begin{equation}\label{eq:pack}
               c(N')\ge A\left(\sum_{v\in I}l_v-
                                     \max_{v\in I}l_v\right).
\end{equation}
\end{lemma}

\begin{proof}
Draw an arrow from every deleted label to its $h'$. Each tail
occurs once and every head is strictly earlier in the fixed order,
so the arrows form a forest. At every time each live tail has a
live head, even if the head was deleted later. Live labels occupy
distinct separating parts. Thus the purchased networks realize at
least the rank of the arrows with live tails, regardless of any
intersections between networks. The score is at least $2-A$ times
the sum of the deleted lifetimes. This proves the first assertion.
For the second, the sum less the largest term is coordinatewise
nondecreasing, so the test with the original lifetimes implies
\eqref{eq:pack} for all the indicated durations.
\end{proof}

We only apply \eqref{eq:pack} to explicitly constructed networks.
Here is the first such test. In each row take a prescribed list of
surviving labels with one entry per label, duration $0\le l_v\le\ell_v$
and mass $m_v\ge0$. At each distinct positive mass threshold $u$,
test the union of shortest paths to $r$ from the labels satisfying
$m_v\ge u$ and $d(v,r)<Al_v$, designating these labels. Skip empty
sets.

\begin{lemma}[Distance to the root]\label{lem:dist}
If $m_v\le\lambda' P_r(t)$ for $0<t<l_v$ and these tests pass, then
\begin{equation}\label{eq:dist}
        \sum_{r,v}m_v(Al_v-d(v,r))_+\le A\lambda' P .
\end{equation}
\end{lemma}

\begin{proof}
At any threshold $u>0$ the included set is empty or agrees with
one of the tests. The sum of the individual shortest distances
dominates the cost of the union. Hence by \eqref{eq:pack} the sum
of $Al_v-d(v,r)$ for the included labels is at most $A$ times
their maximum duration, taken as zero for the empty set. If this
maximum exceeds $t$, an included label gives
$u\le m_v\le\lambda'P_r(t)$. Integrate the deficit bound in $u$,
writing the maximum duration as the integral of the indicator that
it exceeds $t$. Reversing the integrals on this last expression
and summing rows proves the claim.
\end{proof}

We run these tests with $\lambda'=1$ for the durations defined
below and with $\lambda'=\lambda$ for the ray durations in
Section~\ref{sec:rays}. Both lists use $m_v=p_i^r$ for a label of $i$.
The bound also holds for any submasses with the same durations,
without further tests.

\subsection{A flow maximizing all duration thresholds}

We define durations on \emph{all} original labels, including
deleted ones. In row $r$ let $l_v$ be the length of time that
the label $v$ of $i$ is live, outside the root part, and satisfies
$m_v=p_i^r\le P_r(t)$. These times form an initial interval, since
parts coarsen and $P_r(t)$ is nonincreasing. Omit zero durations.
Add a supersource with an arc of capacity $m_v$ to each remaining
label and use the directed capacities of the row to reach $r$.
Denote by $n_v\le m_v$ the injections of a simultaneous flow
maximizing their duration-weighted sum. Over all rows put
\[
                             G=\sum_{r,v} n_v l_v .
\]

Fix the following maximizing flow for the proof. Insert sources
by nonincreasing duration. At each stage augment to a maximum
using residual paths with the fewest arcs, so that the process
terminates even for real capacities~\cite[Theorem~10.5]{Schrijver03}.
A simple augmenting path cannot return to the supersource and hence
cannot decrease an earlier injection. The total on any earlier
prefix cannot increase either, since restricting a path decomposition
to those sources would then exceed their maximum. Take a final
decomposition into simple paths. For every $t>0$, paths from the
\emph{long} sources $l_v\ge t$ realize the maximum flow of those
sources alone, including complete tie classes. Integrating their
total injection over $t$ proves optimality for the weighted objective.
Call the other paths \emph{short} at $t$.

Write $x^+(U)$ for the outgoing capacity in this row and $x(S,T)$
for capacity from $S$ to $T$ for disjoint sets. At a regular time
$t$, a separating nonroot part $U$ is \emph{light} if its primary
label $k(U)$ has $m_{k(U)}\le P_r(t)$. Its primary is then long.
Call the other separating nonroot parts \emph{heavy}.

\begin{lemma}[Light parts]\label{lem:light}
At time $t$ the outward traffic of short paths at any light part
$U$, counted with multiplicity, is at most $x^+(U)-m_{k(U)}$.
For any collection $\mathcal U$ of current light parts there is a
shore $R$ avoiding $r$, containing all these parts, with
\[
              x^+(R)\le\sum_{l_v\ge t}n_v+
                       \sum_{U\in\mathcal U}\bigl(x^+(U)-m_{k(U)}\bigr).
\]
Additional nonroot parts can be included at additional cost at
most the sum of their outgoing capacities.
\end{lemma}

\begin{proof}
Take a minimum cut for the long sources and write $D'$ for its
source shore without the supersource. Thus
\[
          \sum_{l_v\ge t}n_v=x^+(D')+
                           \sum_{\substack{l_v\ge t\\v\notin D'}}m_v .
\]
Equality saturates all the displayed cut arcs by long flow, and
no long flow enters $D'$ on an ordinary arc. A short path cannot
visit $D'$, since it would need to exit to reach $r$.

For a light $U$, abbreviate $k=k(U)$. If $k\notin D'$, the full
injection $m_k$ must leave $U$ on long paths. Otherwise put
$I=U\cap D'$, $A_0=U\setminus D'$ and $C_0=V\setminus(U\cup D')$.
All arcs from $I$ to $A_0$ are saturated by long traffic. By
conservation on $A_0$, at least $x(I,A_0)$ long traffic goes from
$A_0$ to $C_0$, since none enters $D'$. Short paths leaving $U$
can only go from $A_0$ to $C_0$. Their traffic is therefore at most
\[
            x(A_0,C_0)-x(I,A_0)
            \le x^+(U)-x^+(I)\le x^+(U)-m_k .
\]
The first inequality drops the nonnegative capacity from $A_0$
to $D'\setminus U$ on the right, and the second uses the row
cut constraint on $I$.

For the shore take $R=D'\cup\bigcup_{U\in\mathcal U}U$.
By submodularity and disjointness of the parts,
\[
               x^+(R)\le x^+(D')+
                    \sum_{U\in\mathcal U}\bigl(x^+(U)-x^+(D'\cap U)\bigr).
\]
Each primary in $D'$ supplies its service in the intersection term.
Each primary outside $D'$ has a distinct injection arc in the
minimum cut formula. This proves the bound, and adjoining further
parts uses subadditivity.
\end{proof}

\subsection{Using the simultaneous paths to find attachments}

A path from a surviving label should travel almost $Al_v$ in
the price tree, by Lemma~\ref{lem:dist} and the excess bound.
We look for a center a little beyond distance $l_v$ along its
route. On an ascent, any light part encountered there sees this
path as short. Lemma~\ref{lem:light} then pays for ignoring such
contacts entirely.

\begin{proposition}[Exterior services]\label{prop:G}
After the deletion tests, the trial using the original paired
owner paths as centers gives, with $h_G=1/4$,
\begin{equation}\label{eq:G}
\begin{aligned}
 (2A-3-3h_G/2)(G-L)
     \le{}& t_0/q+(p/q)(2D+2F+2\ex)\\
          &+3\ex+2(A+1)P+(F+2P)/h_G .
\end{aligned}
\end{equation}
\end{proposition}

\begin{proof}
A center $c$ of demand $i$ consists of its two paired paths with
their common weight, and has height $H_c=H_i$. Buy both paths if
chosen. For each surviving label $v$ of an unchosen demand make
one attachment decision among chosen centers in rows where $l_v>0$.
Buy a shortest link from $v$ to the center for the best positive gain
\[
                        g_{vc}=2\min(l_v,H_c)-d(v,c),
\]
where the distance is to the union of the two paths. Again a
center with its attachments is a single connected purchase.

To see that these gains add, give private copies to the nonprimary
endpoint occurrences of each chosen owner with $H_i>t$, as in
Proposition~\ref{prop:D}. Each such center connects its two designated
parts together with one additional part for each attached label
with $l_v>t$. These designations are distinct across and within
centers, since live labels occupy distinct parts, and an attaching
demand has no chosen center. Hence before identification each center
earns one rank and each counted attachment earns one. Deducting
twice the integrated nonprimary counts pays for all identifications.
The resulting center contribution is $2H_i-2n_i$ less the two path
costs, with $n_i$ the nonprimary count used in Proposition~\ref{prop:D}.
By \eqref{eq:owner} and \eqref{eq:pathcost}, the expected total
center contribution is at least
\[
                 -p(2D+\Gamma+2N)\ge -p(2D+2F+2\ex).
\]

\paragraph{Available duration and distance.}
Restrict the simultaneous paths to surviving labels. Their weighted
duration is $G_0\ge G-L$, since deletion loses at most $\ell_v$
per label after summing $n_v\le p_i^r$ over rows. Put
$d'_v=(Al_v-\phi(v))_+$. For each path from $v$ to $r$ with excess
$e$, we have $d(v,r)\le\phi(v)+e$, so
\[
     d'_v\le(Al_v-d(v,r))_++e,\qquad
                  \sum_{r,v} n_vd'_v\le AP+\ex .
\]
The sum uses \eqref{eq:dist} with $\lambda'=1$ and one simultaneous
copy of the row capacities.

\paragraph{Matching over a window.}
For each $0<u<h_G$, consider the point at distance $(1+u)l_v$ on
the tree route from $v$ to $r$. If the route is no longer than this,
use a direct ending at $r$. Otherwise offer the path's first forward
crossing there. At a given tree location, collect \emph{all} paths
whose windows contain it, even when they reach it at different
offsets. Their offers fit together in one copy of the directed capacity.
Use the following rules at a location of clock time $t$ with primary
demand $k$.
\begin{itemize}
\item At the root part match to the original $A_i$ paths with $H_i>t$.
Their weight $p_*^r(t)$ leaves unmatched at most $f-p_k^r$ by the
port rule.
\item At a heavy nonroot part match to the original owner list of
the primary endpoint there. Since $p_k^r>P_r(t)$, the definition
of $P_r(t)$ gives $\max_{i<k}p_i^r\le P_r(t)$. Thus $k$ is an owner
with $c_k^r\ge p_k^r-P_r(t)$. At most $f-p_k^r+P_r(t)$ is unmatched.
There is at most one such heavy primary demand at this time, since
a second would have an earlier service above $P_r(t)$. It occurs
on at most two parts.
\item At a light part leave all offers unmatched. The contact is on
the ascent and $t\ge(1+u)l_v>l_v$. Hence the path is short, and
Lemma~\ref{lem:light} bounds all these offers by $f-p_k^r$.
\end{itemize}
An unmatched offer is a failure. Let $U(u)$ be the sum of path
weights times $l_v$ on failures at offset $u$, splitting path
weights for partial matches. Since the window coordinate has
differential $l_v\dd u$, integration of the three bounds gives
\[
                          \int_0^{h_G} U(u)\dd u\le F+2P.
\]

For a fixed offset all paths from a label in one row target the
same location. Thus for this label each center is used to at most
its own weight, and the total over all centers and rows is at most
$\sum_r n_v\le1$. Discard same-demand matches. They cost at most
$2P$ in weighted duration at this offset. Indeed for a label of $i$
their mass in a row is at most $c_i^r$. Throughout $0<t<l_v$ that
increment interval lies below $p_i^r\le P_r(t)$. The intervals are
disjoint and each demand has at most two labels. Integrating in $t$
gives the claim.

\paragraph{Gain at a match.}
The prefix to a match costs at most $(1+u)l_v+e$.
If $H_c<l_v$, the contact must be descending, since an ascent
would require $H_c>t\ge(1+u)l_v$. The remaining tree distance on
the descent is at most $t\le H_c$. Consequently
\[
                  (l_v-H_c)_+\le(2-A+u)l_v+d'_v ,
\]
using $Al_v-d'_v\le\phi(v)\le(1+u)l_v+H_c$ in this case.
The bound also holds when $H_c\ge l_v$. Substituting into the
gain formula gives
\[
           g_{vc}\ge (2A-3-3u)l_v-2d'_v-e .
\]
For a direct ending $\phi(v)\le(1+u)l_v$, so the right side is at
most $-(1+u)l_v$ and zero gain suffices.

The coefficient $2A-3-3u$ lies between zero and one throughout
the window. Thus the loss in this term from failures and discarded
matches is at most $U(u)+2P$. Apply Lemma~\ref{lem:centers} to
the remaining matches, with the path weights as witnesses.
The terms $2d'_v+e$ cost at most $2(AP+\ex)+\ex$ in weighted sum.
Averaging the resulting bound over $u$ gives
\[
\begin{aligned}
 t_0\ge{}&-p(2D+2F+2\ex)\\
         &+q\left[(2A-3-3h_G/2)G_0-
             (F+2P)/h_G-2P-2AP-3\ex\right].
\end{aligned}
\]
This proves \eqref{eq:G} since $G_0\ge G-L$.
\end{proof}
\section{Rays and the remaining load}\label{sec:rays}

For a live label, $P_r(t)$ bounds the portion of its demand's service
below the preceding maximum. Many labels can attain this bound at once.
To control their \emph{sum}, we will try to connect each label to
another label's path by a short prefix of its own path to the root.
The prefix should cost little more than the time $l$ for which we count
the label. If the connection earns one rank throughout this time, we
gain $2l$ against a cost close to $l$.

The difficulty is that the LP allows every label to use the same capacity.
Two consequences will matter. First, the total excess on the prefixes
can greatly exceed $\ex$. We will replace detours near other labels by
shortcuts, discounting the excess where we can do so. Second, even a small
shortfall in the supply of paths to attach to can affect many labels.
When several paths fail to attach at the same physical point, they already
connect their labels to each other. We will apply the packing
test~\eqref{eq:pack} to these connections.

\subsection{Which labels to connect}

Fix a row $r$ and suppress its superscript. Put $\lambda=1.4$,
$\mu=\lambda/(\lambda-1)$ and $r_i=\max_{j<i}p_j$. Say that $i$ is a
\emph{large record} if $p_i>\lambda r_i$. For every other demand $i$
take each surviving label $v$ of $i$ while it is live and outside the
root part. This gives an initial interval of duration $l_v\le\ell_v$.
Call the label in this row with this duration and mass $m_v=p_i$ a
\emph{ray}. Omit zero products and put
\[
                       T=\sum_{r,v}m_v l_v .
\]
While we count a ray, $P_r(t)\ge\min(p_i,r_i)\ge m_v/\lambda$.
Use the distance tests giving~\eqref{eq:dist} on these lists with
$\lambda'=\lambda$. As with all subsequent uses of~\eqref{eq:pack}, a
deletion restarts the tests involving surviving labels. We analyze the
pass with no further deletion.

\begin{lemma}[Remaining load]\label{lem:rays}
For the ray lists on termination we have
\begin{equation}\label{eq:Zbound}
                  Z\le T+L+(\lambda+2\mu)P+F+W .
\end{equation}
\end{lemma}
\begin{proof}
After subtracting forward slack and reverse capacity the load at a
separating part is the service of its primary. Fix a row and time.
Among large records currently primary somewhere, take the last in the
order, say $i$, if any. The $2p_*$ deducted in~\eqref{eq:Z} covers
its at most two parts. All earlier large records have services at
most $r_i=\min(p_i,r_i)\le P_r(t)$. Successive
large records increase by a factor greater than $\lambda$, so the earlier
services sum to at most $\mu P_r(t)$, each counted on at most two parts.
If the root part separates a demand and has a primary outside the large
records, its service is at most $\lambda P_r(t)$. The other contributions
come from rays or deleted labels. A deleted label contributes at most
its original lifetime over all rows by service normalization, for a
total at most $L$. Integration proves the claim.
\end{proof}

\subsection{Paths available for attachment}

At a separating location we want paths crossing toward $r$ of total
weight close to the forward capacity $f$. Call these the \emph{parent}
paths. At the root part the original $A$-paths of all owners with
$H_i>t$ suffice. At a nonroot part whose primary $i$ is a large record,
the original increment $c_i=p_i-r_i$ can leave a substantial shortfall.
We supplement it as follows.

Color the large records cyclically in order with $g=25$ colors. Within
one color the intervals
\[
                     (r_i/\lambda^{g-1},p_i]
\]
are disjoint. Indeed, the $g-1$ intervening records between consecutive
ones of that color raise the preceding maximum of the latter to at
least $\lambda^{g-1}$ times the service of the former. Apply
Lemma~\ref{lem:levels} within each color. Route the displayed interval
lengths simultaneously from the $A$ endpoints to $r$, and separately
from the $B$ endpoints. Pair equal masses of the two path lists
for each owner once and for all. These \emph{supplemental} pairs have
mass at most $p_i$ per owner in the row, hence at most $\mu c_i$ since
$i$ is a large record. Across rows, the original and supplemental pairs
together have mass at most two per demand.

\begin{lemma}[Cost of the owner lists]\label{lem:supplement}
For each original or supplemental path pair take its cost in excess of
$2H_i$ and add twice its integrated number of nonprimary owner occurrences.
The sum $C_{\mathrm{own}}$ with path weights satisfies
\begin{equation}\label{eq:ownerscost}
 C_{\mathrm{own}}\le 2(1+\mu)(D+F)+2(g+1)\ex .
\end{equation}
\end{lemma}
\begin{proof}
By~\eqref{eq:owner} the geodesic cost above $2H_i$ is $2D_i^r$ plus
the two post-meeting lengths. For the original lists the latter lengths
together with $2N$ cost at most $2F$ by the interval argument of
Lemma~\ref{lem:owner}. All these quantities depend only on the owner and
row per unit of mass, so including the supplemental lists multiplies
their bound by at most $1+\mu$. The actual directed excesses instead
use two copies of the capacities for the original lists and two per
color, giving the last term by~\eqref{eq:excess}.
\end{proof}

At a regular separating location with primary $i$ the rule for offering
parent crossings is now fixed.
\begin{itemize}
\item In the root part use the original $A$-paths with $H_j>t$, of total
weight $p_*$.
\item In a nonroot part with a large record $i$ use the supplemental
paths from its endpoint in the part, of weight $p_i-r_i/\lambda^{g-1}$.
\item In any other nonroot part use the ray at its primary label, if
present, of weight $p_i$.
\end{itemize}
Each indicated owner path starts across the cut from $r$, since in the
root case $A_j$ stays outside the root part until $H_j$. It offers its
first forward crossing. The ray rule will lose some crossings when we
shorten paths. Only one list is used at any one location, so the parent
offers there will fit in one copy of the directed capacity.

\section{Restoring paths under repeated use of capacity}\label{sec:restore}

Fix a row and now use $i,j$ for its ray labels. All these labels belong
to the connected component of $r$ since their masses are positive.
For each $i$ separately decompose an $m_i$-flow from $i$ to $r$ within
$x^r$ into simple paths.
A raw path with its weight $\omega$ is a \emph{token} of $i$. Use the
same tokens in both constructions below. Order the rays by nondecreasing
$l_i$, breaking ties once.

Lu and An~\cite[Section~4]{LA26} control repeated use of capacity by
discounting the cost of detours near sources at smaller scales.
Here we must also exhibit a connection to test whenever a shortcut
would be too expensive. We describe first which crossings a shortcut
may discard.

\subsection{Which crossings must survive?}

Let $G_i$ be the geodesic in the price tree from $i$ to $r$. Its first
$l_i$ units ascend through the separating parts where the ray is counted.
For an earlier ray $j$, the first meeting point of $G_i$ and $G_j$ is
at distance at least $l_j$ from $j$. Indeed at every regular time
$0<t<l_j$ the two live labels occupy distinct nonroot parts. The cut of
$j$ separates it from both $i$ and $r$, so its location belongs to $G_j$
alone among these two routes.

For a physical point $x$ let $g_i(x)$ be the coordinate, measured from
$i$, of the nearest projection of its image on $G_i$, and $d_i(x)$ the
tree distance off $G_i$. Write $d(i,x)$ for physical shortest distance.
The tree gives both
\[
  \Phi_i(x):=\phi(i)-\phi(x)=g_i(x)-d_i(x),\qquad
  d(i,x)\ge g_i(x)+d_i(x).
\]
We will \emph{restore} a raw prefix by replacing portions with disjoint
interiors by physical walks through earlier labels, called \emph{jumps}.
To decide which crossings to offer, trace retained portions in the price
tree as usual, but represent each jump by the tree geodesic between its
endpoint images. Call this the auxiliary trace. At a regular location on $G_i$
reached by the trace, inspect its first forward crossing. A retained
crossing can be offered at its physical port. A crossing in a jump is
\emph{missed}, even if some later traversal could offer there. Write $I$
for the length missed. A jump from $x$ to $z$ adds at most
$(g_i(z)-g_i(x))_+$ to $I$, by monotonicity of projection along a tree
geodesic. The physical jump must still visit each such location by
continuity.

A token should serve as a parent along the initial $l_i$ units. As a
child it will seek a parent farther along $G_i$, in a window of width
$\varepsilon l_i$ starting at $l_i$. Extending every walk that far can
be expensive. We allow a token to give up its own search and still
serve other children for part of its initial segment.

Set $\varepsilon=.188$, $a=1+\varepsilon$, $b=.306$, $\beta=a+b$,
$B'=1.3$ and $y=.19$. The constants determining the charges are
\[
\begin{gathered}
 n=10,\qquad K_*=(n+3)/\varepsilon,\qquad
 R_0=2/[n(A-1-b)],\qquad \Omega=\varepsilon+\beta/A,\\
 c_*=1-\varepsilon/2-R_0\Omega,\qquad U=c_*+B',\qquad \Lambda=U/b .
\end{gathered}
\]
The overlap estimate in Section~\ref{sec:matches} will leave a credit
$c_*l_i$ per token before charging the cost of restoration. Thus $U l_i$
covers forfeiting this credit and spending $B'l_i$ on a partial walk.
The choice $\Lambda b=U$ puts the two options on the same scale.

\begin{lemma}[Restoration]\label{lem:restore}
For each token of $i$, writing $l=l_i$, one can construct one of the
following walks and assign it the indicated charge.
\begin{itemize}
\item A \emph{full} walk ends where the raw path first visits coordinate
$al$ of $G_i$. If $|G_i|\le al$, it ends at the physical root instead.
Its directed excess $v$ is at most $bl$. Charge $\Lambda v+K_* I$.
\item A \emph{partial} walk ends at the raw path's first visit to
coordinate $tl$ of $G_i$ for some $0\le t\le1$. It costs at most $B'l$
and misses no crossings up to $tl$. At $t=0$ use the empty walk.
Charge $[U+K_*(1-t)]l$.
\end{itemize}
Summing charges with token weights over all rows gives
\begin{equation}\label{eq:charges}
                         X_*\le yT+Q\ex .
\end{equation}
\end{lemma}

The proof uses two runs, one per option. In each run an earlier ray $j$
will discount the excess of later raw paths inside a region around $j$.
The discount has two duties. It must pay for a physical replacement, and
the regions must cover the portions of the raw paths that we charge.
Together these properties let us sum over all rays even when their
flows use the same arcs.

\subsection{A deterministic shortcut rule}

Give each ray $j$ a closed region $\mathcal B_j$ in the physical graph,
a finite union of subintervals and points on each edge. For a raw prefix
from $i$ ending at $x$, let $w$ be its directed excess integrated with
a multiplier $1-p'$ for each earlier region covering the physical point.
Thus a point covered $h$ times receives multiplier $(1-p')^h$.

\begin{lemma}[Shortcuts]\label{lem:shortcut}
Fix $0<p'<1$ and $k,\zeta\ge0$. At an inspection of an earlier label
$j$ at a point in $\mathcal B_j$, the possible jump goes by two shortest
paths through $j$ to the last contact of the prefix with $\mathcal B_j$.
In units of $l_j$ let $C_j,E_j,J_j$ bound the distance to $j$ at
inspection, the jump's directed excess, and its possible missed length,
respectively. The bounds may depend on the contact.
The rule below produces a walk $Q'$ with the same endpoints satisfying
\begin{equation}\label{eq:shortcut}
           c(Q')+kI\le(1+\zeta)(\Phi_i(x)+w)
\end{equation}
or triggers a deletion, provided at every inspection
\begin{equation}\label{eq:local}
     p'\big[(1+\zeta)E_j+kJ_j-\zeta A\big]
           \le (1-p')\zeta(A-C_j).
\end{equation}
\end{lemma}

\begin{proof}
Subdivide the raw prefix at region boundaries, including isolated contacts.
At a reached subdivision point inspect in fixed order all undecided
earlier labels whose regions contain this point and a strictly later
point of the prefix. At each inspection either jump as specified and
resume at the landing point, or reject $j$ permanently and continue
the inspections. If no jump is taken, retain the next segment. Each
label is inspected at most once.

To derive a decision rule, suppose the scan has finished. Test
\eqref{eq:pack} on the walk together with a shortest link from each
rejected label to its inspection point. These points remain on the walk.
Designate $i$ and every inspected label, including those used for jumps.
As $i$ has a largest truncated duration, unless there is a deletion
\[
 A\sum_{\rm jump}l_j+\sum_{\rm reject}(A-C_j)l_j\le c(Q').
\]
If $E'$ is the retained raw excess, the potential drops telescope, so
$c(Q')\le\Phi_i(x)+E'+\sum_{\rm jump} E_j l_j$.
Write $c(Q')=(1+\zeta)c(Q')-\zeta c(Q')$, using the upper bound on
the first term and the lower bound on the subtracted cost. With
$\eta_j=(1+\zeta)E_j+kJ_j-\zeta A$, this gives
\[
 c(Q')+kI\le
 (1+\zeta)(\Phi_i(x)+E')
 +\sum_{\rm jump}\eta_j l_j-\sum_{\rm reject}\zeta(A-C_j)l_j .
\]

Maintain the right side for decisions made so far, replacing $E'$ by a
weighted sum over \emph{all} raw segments, including skipped ones.
A segment has multiplier zero if a covering label was used for a jump,
and otherwise $(1-p')^h$ for $h$ undecided covering labels. This sum
starts at $w$. At an inspection let $d$ be the current weighted excess
of segments covered by $j$. Jumping changes the entire expression by
$\eta_j l_j-(1+\zeta)d$. Rejecting changes it by
\[
            (1+\zeta)\frac{p'}{1-p'}d-\zeta(A-C_j)l_j .
\]
With weights $p'$ and $1-p'$ these changes average to at most zero
by~\eqref{eq:local}. Take a nonincreasing choice.

Every retained segment ends with multiplier one. Any label covering its
interior also covers both endpoints by closure and subdivision. It could
not have caused a previous jump since that jump would have continued at
least to the end of the segment. It must therefore have been rejected
by the time the segment was retained. The final weighted sum dominates
$E'$, proving~\eqref{eq:shortcut}.
\end{proof}

\subsection{The partial walk keeps every crossing up to its stop}

\begin{figure}[tb]
\centering
\begin{tikzpicture}[x=1cm,y=1cm]
  \coordinate (i) at (0,0);
  \coordinate (j) at (1.45,2.1);
  \coordinate (q) at (7.2,0);
  \coordinate (r) at (13,0);
  \coordinate (h) at (6.59,0);
  \coordinate (s) at ($(j)!.34!(q)$);
  \coordinate (t) at ($(j)!.74!(q)$);
  \coordinate (x) at ($(s)+(.37,1.01)$);
  \coordinate (z) at ($(t)+(.28,.77)$);
  \draw[link] (i) -- (r);
  \draw[road] (j) -- (q);
  \draw[road] (x) -- (s) (z) -- (t);
  \draw[fade,densely dashed,->] (7.2,1.96) -- (7.2,.17);
  \node[anchor=west,align=left,text=grayink] at (7.33,1.85)
       {projection of both $x$ and $z$\\onto the route $G_i$};
  \draw[extra] (h) -- (q);
  \node[dot,label=left:$i$] at (i) {};
  \node[dot,fill=pine,label=left:$j$] at (j) {};
  \node[dot,label=right:$r$] at (r) {};
  \node[dot,label=below:$q$] at (q) {};
  \node[dot,fill=rust,label={[text=rust]below:$x'$}] at (h) {};
  \node[dot,fill=pine,label=above:$x$] at (x) {};
  \node[dot,fill=pine,label=above:$z$] at (z) {};
  \node[below,text=blueink] at (2.1,0) {$G_i$};
  \node[below,text=pine] at (3.2,1.35) {$G_j$};
  \node[below,text=grayink] at (10.3,0) {common suffix};
\end{tikzpicture}
\caption{Suppose $q$ is exactly $l_j$ from $j$. The condition
$g_j\le l_j$ alone would admit points $x'$ just to the left of $q$
on $G_i$, since they project to $q$ on $G_j$. A jump from $x'$ to $z$
could then miss the highlighted segment. The term $\gamma_r d_j$
excludes these points.}
\label{fig:raymeet}
\end{figure}
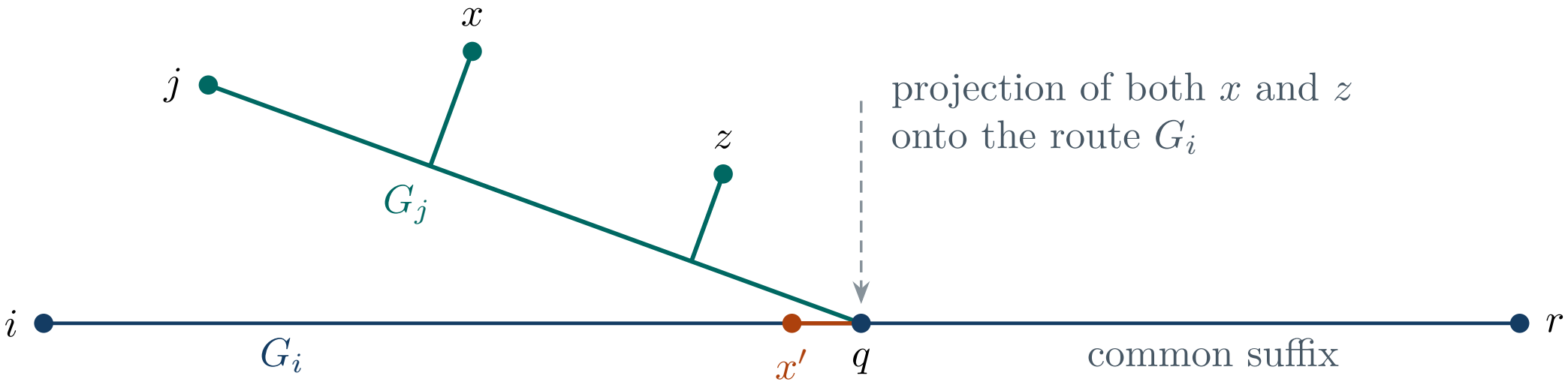

For the first run in a row of $N_r$ rays use
\[
  \zeta=B'-1,\qquad k=0,\qquad
  p'=p_T=\frac{(A-B')(B'-1)}{B'(B'+2)},\qquad
  \gamma_r=(1-p_T)^{N_r}.
\]
Define $\mathcal B_j$ by the two inequalities
\[
 g_j(x)+\gamma_r d_j(x)\le l_j,\qquad
 d(j,x)+d_j(x)\le B'l_j .
\]
The first inequality ensures that both ends of a jump through $j$
project onto $G_i$ at the meeting of $G_i$ and $G_j$. If $g_j(x)<l_j$
the projection on $G_j$ lies strictly before the meeting. At equality
the positive $\gamma_r$ forces $d_j(x)=0$, which also suffices when
the routes meet exactly at $l_j$ (Figure~\ref{fig:raymeet}).
Thus $J_j=0$.

Take $C_j=B'$. For a jump from $x$ to $z$, its cost plus
$\phi(z)-\phi(x)$ is at most
\[
   2B'l_j-2d_j(x)+g_j(x)-g_j(z)\le(2B'+1)l_j
\]
by the second region inequality. With $E_j=2B'+1$,
condition~\eqref{eq:local} reduces to
$p_T B'(B'+2)\le(B'-1)(A-B')$, met with equality.

Along a raw path of $i$, stop at the \emph{first} event
$g_i(x)+w=l_i$, with $w$ evaluated on the prefix up to $x$.
This continuous sum starts at zero and reaches at least $l_i$ by the
first visit to coordinate $l_i$, even if $g_i$ decreases on some pieces.
We claim that the entire raw path through this event lies in
$\mathcal B_i$. For any prefix up to the event with raw cost $c_{\rm raw}$,
all multipliers are at least $\gamma_r$, so
\[
 w\ge\gamma_r(c_{\rm raw}-g_i(x)+d_i(x))\ge 2\gamma_r d_i(x).
\]
Hence $g_i(x)+\gamma_r d_i(x)\le g_i(x)+w\le l_i$. For the second,
Lemma~\ref{lem:shortcut} gives
\[
 d(i,x)\le B'(g_i(x)-d_i(x)+w)\le B'(l_i-d_i(x)).
\]
Since $B'\ge1$, this implies $d(i,x)+d_i(x)\le B'l_i$.

Here and in the next run only finitely many shortcut tests are needed
for containment. Subdivide at the breaks of the tree map, projections
and physical distances from labels, and at region boundaries and isolated
contacts. On each resulting segment the distances, $g_i,d_i$ and $w$
are affine. Insert the stopping points, including the first attainment
of the full run's clipping threshold if reached. Test the lemma
independently at every subdivision endpoint of the charged portion,
including the cutoff itself. The region inequalities
then hold throughout by affinity. The walks used to prove containment
at different endpoints need not extend one another.

Write $w_T$ for the discounted integral through the event and set
$t=g_i(x)/l_i=1-w_T/l_i$ there. The event may occur off $G_i$.
By continuity the raw path has already visited the point at coordinate
$tl_i$ on $G_i$. Restore to its first such visit, testing this endpoint
as well. The discounted integral there is at most $w_T$, so the walk
costs at most $B'(tl_i+w_T)=B'l_i$ and has no misses. At $t=0$ take
the empty walk. The partial charge is exactly $Ul_i+K_* w_T$.

\subsection{The full walk allows a controlled loss of crossings}

For the second run set $t_j(x)=a-\Phi_j(x)/l_j$ and define $\mathcal B_j$
by
\[
              g_j(x)\le al_j,\qquad
              d(j,x)\le(\beta-t_j(x))l_j .
\]
The second inequality allows a walk from $j$ whose excess is at most
$bl_j$. We will use the dependence on the potential drop to control
both the cost and the advance of a jump.

Consider a jump from $x$ to $z$ via $j$, measuring lengths and potentials
in units of $l_j$ for this calculation. Write $t=t_j(x)\ge0$. We can
take $C_j=\beta-t$. Adding the two distance bounds and
$\phi(z)-\phi(x)=\Phi_j(x)-\Phi_j(z)$ gives $E_j=2(\beta-t)$.
We claim that
\[
                      J_j=\min(t,\varepsilon+b/2)
\]
bounds the missed length. If the meeting of the routes lies farther than
$a$ from $j$, both endpoints project onto $G_i$ at the meeting.
Otherwise the projection of $z$ on $G_i$ has potential at least
$\phi(j)-a$. Indeed if it lies past the meeting toward $r$, it lies on
the common suffix at distance $g_j(z)\le a$ from $j$. The projection
of $x$ on $G_i$ has potential at most $\phi(x)=\phi(j)-a+t$. It also
has potential at most $\phi(j)-1+b/2$. For $g_j(x)<1$ this follows
because it is the meeting point. For $g_j(x)\ge1$ use
\[
 g_j(x)+d_j(x)\le d(j,x)\le b+g_j(x)-d_j(x)
\]
to obtain $d_j(x)\le b/2$ and hence $\phi(x)\le\phi(j)-1+b/2$.
The potential drop between the projections is exactly the increment
of $g_i$, proving the claim.

Set
\[
  k=K_*/\Lambda,\qquad \zeta=y/(a\Lambda),\qquad
  p'=p_F=\min_{t\in\{0,\varepsilon+b/2\}}
       \frac{\zeta(A-\beta+t)}{(2+\zeta)(\beta-t)+kt} .
\]
Both runs have $0<p'<1$ for the chosen parameters. In this run
\eqref{eq:local} becomes
\[
 p_F\big[(2+\zeta)(\beta-t)+k\min(t,\varepsilon+b/2)\big]
       \le\zeta(A-\beta+t).
\]
It holds by linearity between the two tested values of $t$ and by
monotonicity thereafter.

Stop the raw path at the endpoint specified for a full walk in
Lemma~\ref{lem:restore}. In particular, if $|G_i|=al_i$, continue
all the way to the physical root. Throughout this prefix $g_i(x)\le al_i$
by first passage or by the route length. Put
\[
                      d_*=\frac{U-y}{\Lambda(1+\zeta)}.
\]
At every tested prefix endpoint where $w\le d_*l_i$,
\eqref{eq:shortcut} bounds the restored excess $v$ and misses by
\[
 v+kI\le\zeta \Phi_i(x)+(1+\zeta)w
        \le \zeta al_i+(1+\zeta)d_*l_i=bl_i .
\]
Consequently $d(i,x)\le c(Q')=\Phi_i(x)+v\le(\beta-t_i(x))l_i$.
The charged raw portion again lies in its own region, by the finite
tests described above.

\subsection{Charging each unit of capacity}

\begin{proof}[Proof of Lemma~\ref{lem:restore}]
Let $w_F$ be the full run's discounted integral on the stopped raw
path, clipped at $d_*l_i$. Use the full walk if the integral before
clipping is at most $d_*l_i$, including equality. Its charge is at most
$yl_i+\Lambda(1+\zeta)w_F$ by the preceding estimate. Otherwise use the
partial walk. In this case $yl_i+\Lambda(1+\zeta)w_F=Ul_i$. In either
case the charge is at most
\[
              yl_i+\Lambda(1+\zeta)w_F+K_* w_T .
\]

For each run start with the measure on directed physical edges given
by capacity times directed excess, of total mass $\ex$ over the rows.
Process labels in the fixed order in each row. When processing $i$,
multiply the remaining measure in $\mathcal B_i$ by $1-p'$. The charged
raw prefixes of this label lie entirely there. For the full run in the
clipped case take the prefix through the first attainment of $d_*l_i$.
The flow of $i$ alone fits the directed capacities, so the decrease is
at least $p'$ times the sum over its tokens of $\omega w_F$ or
$\omega w_T$ for the respective run. Indeed the multipliers already
applied are exactly those in that discounted integral. Telescoping
separately in the two runs gives
\begin{equation}\label{eq:Q}
 \Lambda(1+\zeta)\sum\omega w_F+K_*\sum\omega w_T
   \le \left(\frac{\Lambda(1+\zeta)}{p_F}+\frac{K_*}{p_T}\right)\ex
   = Q\ex .
\end{equation}
The remaining $yl_i$ terms sum with weights to $yT$.
\end{proof}

\section{Matching paths and buying connected groups}\label{sec:matches}

We now have short walks for the individual tokens. To earn the rank
credit we must buy walks that meet, and keep enough of each walk to
preserve the meetings. We first specify possible matches along
\emph{entire} windows. Only after counting failures will we choose
where to stop each walk.

\subsection{Parent and child offers}

Use the parent rule of Section~\ref{sec:rays}. For a ray of duration $l$
a full token offers along its first $l$ units and a partial token up to
$tl$. Each full token also offers as a child in its window $[l,al]$.
In both roles offer the first forward crossing in the auxiliary trace
unless it is missed. Every actual offer therefore uses a traversal of
the raw path. Beyond the end of the route the child succeeds directly
at the physical root.

At each directed port of capacity $x$, place the parent offers
consecutively in $[0,y')$, using $y'\le x$ by the parent rule. For
\emph{each child label separately}, lay out its offers consecutively
from zero in $[0,x)$. These fit by feasibility of that label's raw flow.
Use the port matching of Section~\ref{subsec:port}. A matched piece maps
by translation to a piece of parent mass. All unmatched pieces lie
in $[y',x)$. Different child labels can use the same parent mass or
the same unoccupied capacity.

For the measure of these intervals, integrate length in the capacity
coordinate against length along the separating segments, summing over
ports and rows. Let $I_p$ and $I_c$ be the weighted missed lengths on
initial segments and on child windows. They have disjoint interiors on
each route, so $I_p+I_c\le\sum_{\rm full}\omega I$.

\begin{lemma}[Unoccupied capacity]\label{lem:port}
The measure of unoccupied parent capacity is at most
\begin{equation}\label{eq:port}
 R=F+\frac{2\mu P}{\lambda^{g-1}}+L
      +\sum_{\rm partial}\omega(1-t)l+I_p .
\end{equation}
\end{lemma}
\begin{proof}
At a location with primary $i$, sum $x-y'$ over ports. Relative to the
forward slack $f-p_i$, the root rule loses nothing since $p_*\ge p_i$.
The supplemental rule loses $r_i/\lambda^{g-1}$. Among currently primary
large records the $r_i$ are at most $P_r(t)$ and grow geometrically,
since at the next record $r_j\ge p_i>\lambda r_i$. Each has at most
two parts. Their integrated loss gives the second term.
For other nonroot parts deleted labels cost at most $L$ as in
Lemma~\ref{lem:rays}. On surviving rays only the uncovered ends of
partial walks and the initial misses remain.
\end{proof}

\subsection{Bounding failures by overlaps}

For analysis take one common $u$ uniform on $(0,\varepsilon)$ and
ask each full token of $i$ to attach at coordinate $(1+u)l_i$. A
failure is a missed crossing or an unmatched offer. Write $\mathcal U(u)$
for the sum of $\omega l_i$ on failed pieces, using each piece's weight
if a token splits. We need to bound the multiplicity with which
unoccupied capacity can cause failures. To see the issue, consider
two labels offering at the same port. The corresponding offsets may
be different. We count overlaps in the product of location and
capacity \emph{before} restricting the windows to any one offset.

\begin{lemma}[Failures]\label{lem:fail}
After the packing tests in the proof, with
$n=10$, $K_*=(n+3)/\varepsilon$, $R_0=2/[n(A-1-b)]$ and
$\Omega=\varepsilon+\beta/A$,
\begin{equation}\label{eq:fail}
  2\E_u\mathcal U(u)\le
      K_* R+2I_c/\varepsilon+
       R_0\sum_{\rm full}\omega(\Omega l+v).
\end{equation}
\end{lemma}
\begin{proof}
Fix a full token of $i$, of weight $\omega_i$ and excess $v_i$.
List each earlier label $j$ in this row with a positive-measure
overlap between its unmatched offers and this token's unmatched offers.
For each such $j$, let $u_j$ be the infimum of its offsets in these
overlaps, ignoring null sets. Choose one witnessing prefix of a token
of $j$ up to this overlap, by a one-sided limit. Indeed, subdivide
the separating segments wherever the cut or parent list changes, at
all route, initial segment and window boundaries, and at the images of
all traversal breaks of the traces and physical walks. On each open
subsegment the offering traversals and mass intervals are fixed, so
one such subsegment realizes the infimum at an endpoint.
The two walks meet physically in the limit. The prefix from $j$ costs
at most $(1+u_j)l_j+bl_j$, by potential drop and the full excess bound.

Test~\eqref{eq:pack} on the entire restored walk of $i$ together with
these prefixes, designating $i$ and the listed labels. Since $i$ has a
largest duration and its walk costs at most $al_i+v_i$, the test gives
the following bound, with $S$ local to this token.
\[
                    S:=\sum_j(A-1-b-u_j)l_j\le al_i+v_i .
\]
There is a second test when the list is nonempty. Every contact is in
the window of $i$, so the prefixes still meet the walk of $i$ if we
remove an initial portion. More precisely, start its suffix at the
first \emph{physical} visit to coordinate $l_i$ on $G_i$. Each regular
window contact at positive offset is on the suffix by continuity of
the physical walk in the tree. The limiting contacts remain there
since the suffix is closed. The discarded prefix costs at least $l_i$
by tree distance. Test the suffix together with the same earlier
prefixes, now designating only the earlier labels. For $m=\max_j l_j$,
the price of dropping $i$ from the designated set is $Am$, giving
\[
                         S\le\varepsilon l_i+v_i+Am .
\]

Omit overlaps with one longest earlier label for this token. The sum
$S'$ over the remaining labels is smaller by at least $(A-\beta)m$.
Combining the two tests,
\[
 S'\le v_i+\min\{al_i-(A-\beta)m,\ \varepsilon l_i+\beta m\}
       \le v_i+(\varepsilon+\beta/A)l_i .
\]
The two affine bounds meet at $Am=l_i$ and have opposite slopes.
For an empty list take $S'=0$.

All overlaps with $j$ occur along a remainder of its window of length
at most $(\varepsilon-u_j)l_j$. At any location our fixed token offers
width at most $\omega_i$, and $j$ covers each capacity coordinate at
most once. Since $(\varepsilon-u)/(A-1-b-u)$ decreases on the window,
the measure of remaining overlaps for this token, summed over $j$, is
at most
\[
       \frac{\omega_i\varepsilon}{A-1-b}\,S'
          \le\frac{\omega_i\varepsilon}{A-1-b}(\Omega l_i+v_i).
\]

At a fixed port and capacity coordinate let $m'$ be the multiplicity
of unmatched offers. These occurrences are all from distinct labels.
If $m'\ge1$, at most $m'-1$ pairs were omitted. The earliest occurrence
omits none here and each later one omits at most one. At least
$\binom{m'-1}{2}$ pairs remain. For $n=10$ we have
\[
          m'\le (n+3)/2+\tfrac1n\binom{m'-1}{2}
\]
by $(m'-1-n)(m'-2-n)\ge0$. At zero multiplicity the constant alone
suffices. Integrate over unoccupied capacity. The constant contributes
at most $(n+3)R/2$, and the pair term is bounded by the preceding
overlap estimates summed over fixed tokens and divided by $n$.
Finally $\varepsilon\E_u\mathcal U(u)$ equals this integral of
multiplicity plus $I_c$, since the length element on a window is
$l_i\dd u$. Multiplication by $2/\varepsilon$ proves~\eqref{eq:fail}.
\end{proof}

\subsection{One offset and the resulting groups}

Choose the common offset to minimize
\[
             u\sum_{\rm full}\omega l+2\mathcal U(u).
\]
Its value is at most the uniform average. To realize a minimum, pull
back all the subdivisions in the proof of Lemma~\ref{lem:fail} to
the offset axis by the maps $u\mapsto(1+u)l_i$, and take their union.
The matching pattern is constant within each open cell and the
objective is affine there. Use a minimizing one-sided endpoint,
keeping the choices of that open cell throughout.

For a matched or unmatched offer, keep the full token's prefix to the
offered crossing. For a missed crossing, keep the prefix to a physical
passage \emph{within the very jump} that missed it. Such a passage
exists by continuity. For direct success keep the walk through the
physical root. In all cases the prefix costs at most $(1+u)l+v$ by
additivity of excess. A partial token keeps its entire restored walk.

Every initial offer used as a parent is still on the kept prefix.
For a full token its first forward crossing in the auxiliary trace
precedes the window crossing. If the latter is in a jump, the retained
offer must precede the start of that jump. This explains why stopping
at the first physical visit anywhere on the walk could be too early.
These assertions pass to the chosen one-sided limit. We can fix the
physical traversal within a jump on the open cell, since the subdivision
includes its traversal breaks. The order of occurrences along the walk
is preserved weakly at the limit, and matched physical points still
coincide.

Follow each matched piece to its parent. A contact at a nonroot
location is on the ascent at clock time at least $(1+u)l_i$.
If its parent is a ray $j$, the latter is counted then and has
$l_j>l_i$. This strict inequality between fixed durations holds in the
open cell, hence also for the labels inherited at its endpoint. On the
descent every parent is an original owner. Thus every chain ends at
an owner pair, a direct success, a failed full piece or a partial
piece. In the last three cases call the terminal piece a \emph{free
leader}. Group the pieces reaching the same terminal mass, including
both entire paths of an owner pair and keeping even childless owner
mass. Each group is physically connected.

Lu and An~\cite[Sections~6.3--6.4]{LA26} compose injective successor
maps on path copies of a common mass. We compose translations of
intervals of mass. For polynomial running time we must bound the
number of new interval boundaries this creates.

\begin{lemma}[Splitting the groups]\label{lem:groups}
The groups can be formed by polynomially many splittings into pieces
of equal weight within each group. Each piece occurs once and a group
contains at most one ray piece of any given label.
\end{lemma}
\begin{proof}
Use distinct tagged mass intervals for tokens and for paired owner
paths, even for coincident walks. The two sides of an owner pair share
their fixed mass coordinate. For any one child label the target is
one location, regardless of token. At that location each parent mass
point offers at most once, with at most one side of an owner pair
eligible. Thus matches from the label give injective translations on
disjoint pieces to disjoint parent pieces. If the parent rule uses
a ray there, all matches go to the \emph{same} successor label
$j(i)$, even though its tokens can differ.

Compose these translations from longer to shorter labels to map each
piece to its terminal interval. For each label the composed map is
injective by induction. Its own free pieces are on separate intervals
that cannot be reached by continuing to longer rays. If $a_i$ is the
initial number of pieces of $i$ and $b_i$ the number after composition,
\[
                 b_i\le a_i+b_{j(i)}
\]
when there is a ray successor, and $b_i\le a_i$ otherwise. Each internal
breakpoint of the successor can split at most one incoming piece of
$i$ by injectivity. Keeping even redundant breakpoints fixes the
entire chain on each piece. The recurrence is additive along chains,
so $\sum_i b_i$ is polynomial. Finally overlay all images on each
terminal interval and pull each resulting cell back to the contributing
labels. The cell length is the common weight, and injectivity gives
the stated uniqueness.
\end{proof}

\subsection{Rank and repeated designations}

For each demand independently select at most one group ending at
one of its original or supplemental pairs, with probability
$\alpha\omega$ per group of weight $\omega$, where $\alpha=.001$.
This is possible since owner mass is at most two per demand. Select
each free group independently with probability $\alpha\omega$.
Buy the selected groups, charging the sum of their individual walk
costs. Below, all expected costs and rank losses are divided by
$\alpha$, and rank losses are doubled as in~\eqref{eq:timed}. Thus a
cost for one group enters with its weight $\omega$.

At a fixed time designate one part per ray piece during its duration
and the two endpoint parts per owner while $H_i$ exceeds the time.
Temporarily use private copies for repeated designations. In a group
with $k$ counted rays and indicator $o$ of a counted owner, connectivity
gives rank at least $(k+2o-1)_+$ against a target $k+o$. A deficit of
one is possible only for $k>0$ and $o=0$. In a group with a failed or
partial leader this costs at most twice the leader's duration since
all descendants are shorter. We treat direct leaders and groups whose
owner expires first below.

When we identify the copies, each identification costs at most one
rank. Indeed, merging two designated vertices decreases their number
by one and cannot increase the number of connected components. Other
physical intersections can only increase the resulting rank. Give a
private copy first to every nonprimary owner occurrence and pay for
it by~\eqref{eq:ownerscost}. The remaining primary owner designations
are distinct since we choose at most one owner group per demand.
We can therefore bound all further losses by counting colliding pairs
involving rays.

\begin{lemma}[Repeated designations]\label{lem:repeat}
The expected doubled loss from these further identifications, divided
by $\alpha$, is at most $5\alpha T+4\lambda P$.
\end{lemma}
\begin{proof}
Live primary labels occupy distinct parts. At a fixed time let $h'$
be the total counted ray weight of a given label over all rows. It is
at most one by normalization, and $\int\sum h'\dd t=T$ with the sum
over labels. By Lemma~\ref{lem:groups} distinct occurrences of this
ray label lie in distinct groups. Two distinct groups have joint
selection probability at most the product of their marginal
probabilities, by independence or exclusion. The expected number
of selected ray pairs of the label is at most $\alpha^2(h')^2/2$.
Against its primary owner occurrences in other groups the corresponding
bound is $2\alpha^2h'$, since the owner weight is at most two.
Integrating, doubling and dividing by $\alpha$ gives $\alpha T+4\alpha T$.

Within one group a ray can coincide with a primary owner designation
only at the same label. The owner must be original, since a large
record has no ray in that row. Its entire original interval lies below
$p_i\le\lambda P_r(t)$ while the ray is counted. For each endpoint,
the colliding groups use disjoint pieces of that interval by
Lemma~\ref{lem:groups}. The intervals are disjoint among owners, with
at most two endpoints each. This gives another $4\lambda P$ in the
stated units.
\end{proof}

\subsection{When an owner expires first}

Consider a group with owner height $H$ and a longest directly attached
child of duration $z>H$. Call one such child the \emph{winner}.
It attached on the descent, since a nonroot attachment in the open
cell would require $H>t\ge z$. Its owner is therefore original.
Also count each direct free leader as a winner with $H=0$ and $z$
equal to its own duration.
All other descendants have duration at most $z$, so the remaining
doubled rank deficit is at most $2\sum(z-H)$ over winners. Here and
in the following lemma sums over winners include the group weights.

\begin{lemma}[Winners]\label{lem:winners}
For $E_*=\ex+A\lambda P$ and $M_*=2D+2F+2\ex+6t_0$,
\[
                      2\sum(z-H)\le4E_*+M_*+5\sum v ,
\]
where $v$ is the excess of the winner's restored full walk.
\end{lemma}
\begin{proof}
Write $w$ for the cost of the winner's kept prefix. There are two ways
to compare $w$ with the durations. First, a direct winner already
reaches $r$. For any other winner follow the matched $A$-path's suffix
to $r$. The remaining tree distance on the descent is at most the
clock time at the contact, hence at most $H$. This holds also in the
one-sided limit. Thus the suffix costs at most $H$ plus its excess.
There is just one such suffix per winning owner piece, so their total
excess is at most $\ex$ by feasibility of the original $A$ list.
Winner mass per label in a row is at most its ray mass. Applying
\eqref{eq:dist} to this submass gives
\[
                         A\sum z\le\sum(w+H)+E_* .
\]

Second, each nondirect winner and its owner are from different demands
since $z>H$. Join its prefix to both owner paths. If the owner's two
original label lifetimes sum to $2H-h'$, the three labels earn doubled
rank at least $4H-2h'$ in the triple comparison. Indeed the winner is
live throughout $[0,H)$, so each live owner label contributes a rank
there. The cost is at most $w+2H+2D_i^r+\gamma$ by~\eqref{eq:owner}.
A demand supplies at most one unit of original owner mass and at most
one unit of winner mass from each of its two labels. Thus
Lemma~\ref{lem:triples} bounds the weighted triple profit by $6t_0$.
As $\sum h'\le N$ on these owner pieces, \eqref{eq:pathcost} gives
\[
                         2\sum H\le\sum w+M_* .
\]
Direct winners can be included here because $H=0$.

Four times the first comparison plus the second gives
$4A\sum z-2\sum H\le5\sum w+4E_*+M_*$. Use $w\le az+v$ and
$4A=5a+2$ to conclude.
\end{proof}

\subsection{The gain from all rays}

\begin{proposition}[Total ray duration]\label{prop:ray}
With $\chi=c_*-5\alpha-y$ and $E_*,M_*$ as in
Lemma~\ref{lem:winners}, the local trials give
\begin{equation}\label{eq:T}
\begin{aligned}
 \chi T\le{}&
   t_0/\alpha+2(1+\mu)(D+F)+(2g+2+Q)\ex\\
   &+(4\lambda+2K_*\mu/\lambda^{g-1})P
      +K_*(F+L)+4E_*+M_* .
\end{aligned}
\end{equation}
\end{proposition}

\begin{proof}
Score each selection by twice the integrated target rank less the
deficits, identifications and additive costs above. This is a lower
bound on the saving in~\eqref{eq:timed}. All deductions are fixed
individual or pair terms, including a single term for a collision
within one group. We can compute its conditional expectation from
individual and joint selection probabilities. Fixing the choices one
at a time without reducing that expectation and applying timed
completion shows that the expected score is at most $t_0$.

Compute this expectation divided by $\alpha$. The owners pay at most
$C_{\mathrm{own}}$ after crediting $2H$ and charging nonprimary
occurrences. A partial leader loses its entire $2l$ and costs at most
$B'l$. A full token earns $2l$ and pays at most $(1+u)l+v$ plus $2l$
on failure. By the choice of offset, averaging $u$ and using
\eqref{eq:fail} leaves from the full tokens at least
\[
  \sum_{\rm full}\omega\big[c_*l-(1+R_0)v\big]
       -K_*R-2I_c/\varepsilon ,
       \qquad c_*=1-\varepsilon/2-R_0\Omega .
\]
Lemma~\ref{lem:winners} adds at most $5v$ per full piece to the
excess cost, since a piece can win only once, and costs $4E_*+M_*$
besides. Now $6+R_0\le\Lambda$ and $2/\varepsilon\le K_*$.
Substituting~\eqref{eq:port}, the two miss terms together cost at most
$K_*\sum_{\rm full}\omega I$. For a partial token, the cost $B'l$,
the uncovered length charge $K_*(1-t)l$ and the forgone credit $c_*l$
sum to precisely its charge in Lemma~\ref{lem:restore}.
Thus, including Lemma~\ref{lem:repeat}, we have
\[
\begin{aligned}
 t_0/\alpha\ge{}&c_*T-X_*-C_{\mathrm{own}}-5\alpha T-4\lambda P\\
   &-K_*\big(F+2\mu P/\lambda^{g-1}+L\big)-4E_*-M_* .
\end{aligned}
\]
Insert~\eqref{eq:ownerscost} and~\eqref{eq:charges} and rearrange.
\end{proof}

\section{Rounding by isolated pairs}\label{sec:finish}

Consider an instant with just two separating parts. Every separated demand
runs between them. Even if the contribution to $Z$ vanishes, the two parts
can carry a large load, since $Z$ omits two copies of the largest current
service in each row. We would like to pay directly for one shortest path
between the parts. But the growth history alone gives us no purchased edges
inside either part, so the other demands may still require connections.

We extend this idea to pairs of parts isolated from the remaining demands.
We buy one path for each of certain recurring lists of demands, then exhibit
an inexpensive capacity vector for the cuts that survive the purchases.

\subsection{One purchase per signature}

Inspect the partition once in each open interval between mergers, including
the initial interval, and once at termination. At such an instant form the
multigraph on parts with one edge for each currently separated demand. An
\emph{isolated pair} is a component on two vertices. Equivalently, the two
parts have identical nonempty lists of crossing demands. This is the
autarkic-pair condition of Gupta and Traub~\cite[Definition~4.1]{GT26},
applied to our growth history. The idea of buying paths for such
pairs before rerunning growth is due to Ahmadi et
al.~\cite[Section~8.1, Algorithm~9]{AGHJM25}. Their analysis builds on
the distinction between cuts crossed once and cuts crossed several
times by an optimum forest in their earlier work on prize-collecting
Steiner Forest~\cite[Definition~33 in the preprint]{AGHJM24}.

We call the two parts of an isolated pair its \emph{arms}, the list
its \emph{signature}, and the first demand $i$ on the
list in our fixed order its \emph{representative}. Thus $i$ is primary on both
arms. Every demand meeting their union has both endpoints there. We call a
demand or a part outside this union \emph{exterior} to the pair.

Write $s_U=q_U-1$ for the slack of a separating part $U$. The distance
between two service profiles is their total variation
\[
  \operatorname{TV}(i,j)
  =\tfrac12\sum_r |p_i^r-p_j^r|
  =\sum_r(p_i^r-p_j^r)_+ .
\]
Use the constants
\[
 \sigma=\tfrac25,\qquad C=\frac{4}{1-\sigma}=\tfrac{20}3,\qquad
 b_p=1/C,\qquad \delta=b_p/2 .
\]
Here $C$ will be our cost factor for completing the purchases.
Call an occurrence of an isolated pair \emph{good} if it passes the following
tests in order.
\begin{enumerate}
\item Both arms have slack at most $\delta$.
\item The representative satisfies $\theta_i\ge b_p$.
\item Every currently separated exterior demand $Q$ satisfies
      $\operatorname{TV}(i,Q)>\delta$.
\end{enumerate}
The second test lets us turn a cost bound weighted by owner mass into the cost
of a whole path. The third test makes the choice of path consistent over time.

\begin{lemma}\label{lem:signatures}
Two good occurrences sharing a crossing demand have the same signature.
\end{lemma}
\begin{proof}
At the same instant the shared demand determines the pair. Otherwise,
orient both pairs by the endpoints of that demand. The partition only coarsens,
so each earlier arm is contained in the corresponding later arm. All the
earlier crossing demands therefore remain on the list. Any new demand $Q$ on
the later list was already separated earlier and was exterior to the earlier
pair. Indeed, if it had met an earlier arm, it would have crossed that arm.

Let $i$ be the earlier representative and $U$ either later arm. For each of
$i,Q$ an endpoint is opposite $r$ across the cut of $U$. Hence
$q_U^r\ge\max\{p_i^r,p_Q^r\}$. Summing gives
$1+\operatorname{TV}(i,Q)\le q_U\le1+\delta$, contrary to the earlier
third test.
\end{proof}

Buy a shortest path for each representative of a good occurrence, once per
distinct representative. Contract the union of the paths and run ordinary
growth and pruning for the remaining demands. Expand the purchases and remove
redundant edges. Let $\pair$ be the cost of this candidate. All decisions use
only the given solution, the original history and shortest paths. The
capacities constructed below serve to bound the cost of ordinary growth.

Let $u_i$ be the sum of the two label lifetimes of demand $i$. Thus
$\sum_i u_i=Y_s$, and $Y_{\mathrm{free}}:=\sum_{i\text{ unbought}}u_i$
is the separating price at parts whose primary was never bought.
The nonprimary time of $i$, counting both endpoints, is $2H_i-u_i$.
Consequently $N=\sum_i\theta_i(2H_i-u_i)$. Using $d_i\ge 2H_i$ and
$\theta_i\ge b_p$ for each purchase, we obtain
\begin{equation}\label{eq:buyreps}
  \sum_{i\text{ bought}}d_i
  \le Y_s-Y_{\mathrm{free}}+\frac{N+S}{b_p}
  \le Y_s-Y_{\mathrm{free}}+C(2D+2F+2\ex)
\end{equation}
by \eqref{eq:pathcost} and \eqref{eq:separate}. This reserves a unit of
price for every occurrence of a bought primary, even when that occurrence
did not cause its purchase.

\subsection{Which terminals need service?}

Fix a row $r$. At a good occurrence put $p'=p_i^r$ and let $\beta'$ be the
largest service in this row of a currently separated exterior demand, or
zero if none exists. For an arm $U$ put $e_U=q_U^r-p'$. The arm is
\emph{eligible} in this row if
\[
      p'>0,\qquad \tfrac54\beta'\le p',\qquad e_U<p'/4 .
\]
These are the arms where we seek a substantial reduction in capacity.
The cutoff $p'/4$ gives $q_U^r<5p'/4$, exactly the comparison needed
to order eligible arms.

\begin{lemma}\label{lem:eligible}
Suppose $W$ and $U$ are eligible arms of different signatures in the same
row, with $W$ earlier than $U$. If $r\in U$ then $W\subseteq U$, and
otherwise $W\cap U=\varnothing$. At a single instant at most one pair
has an eligible arm in this row.
\end{lemma}
\begin{proof}
The representative of $U$ was separated at the earlier instant. If it had
met the earlier pair, it would have crossed that pair, contradicting
Lemma~\ref{lem:signatures}. Denote the two representative services by
$p_W,p_U$. By eligibility, $q_U^r<5p_U/4\le p_W$. Thus neither endpoint of
the earlier representative is opposite $r$ across $U$, by the directed
cut constraints. One of these endpoints is in $W$, so coarsening gives
the claim. For two simultaneous pairs each representative would be exterior
to the other pair, forcing both $5p_U/4\le p_W$ and $5p_W/4\le p_U$ with
positive services.
\end{proof}

Call a terminal \emph{protected} in row $r$ if it satisfies both of the
following conditions throughout the history.
\begin{itemize}
\item It belongs to no eligible arm avoiding $r$.
\item At each eligible arm containing $r$, it belongs to that arm or to an
active part exterior to the pair.
\end{itemize}
The allowance for exterior active parts will be paid for by
Lemma~\ref{lem:light}. For each protected terminal $v\ne r$ set
$p_v=\max_{i:\,v\in P_i}p_i^r$ and set $p_v=0$ at all other vertices.
The original capacities $x=x^r$ then satisfy
$x^+(S)\ge p(S):=\max_{v\in S}p_v$ for every $S$ avoiding $r$, with
$p(\varnothing)=0$. Here $x^+(S)$ and $x^-(S)$ denote capacity leaving and
entering $S$, respectively. We keep each arc as a separate copy of its
undirected edge, writing $x(\delta S)=x^+(S)+x^-(S)$.

\subsection{Pruning a directed row}

We want to retain the individual services of the protected terminals.
At a vertex where no service is required, we can also insist that at
least as much capacity enters as leaves. This local condition will bound
the retained load of every eligible arm simultaneously.

\begin{lemma}[Pruning]\label{lem:prunedrow}
Let $x\ge0$ be arc capacities, $p_v\ge0$ vertex requirements with $p_r=0$,
and $x^+(S)\ge p(S)$ for all $S\subseteq V\setminus\{r\}$. There exists
$0\le z\le x$ such that
\[
  z(\delta S)\ge p(S) \quad (r\notin S),\qquad
  z^+(v)\le z^-(v) \quad (v\ne r,\ p_v=0).
\]
The first condition counts undirected copies. The second uses their original
orientations.
\end{lemma}
\begin{proof}
Give the cut constraints multipliers $y_S\ge0$ and the constraints
$z^-(v)-z^+(v)\ge0$ multipliers $\lambda_v\ge0$, extending $\lambda$ by
zero at $r$ and at vertices with positive requirement. By Farkas'
lemma~\cite[Theorem~5.3]{Schrijver03},
feasibility is equivalent to the following inequality for every such choice,
where $a=uv$ denotes an arc with tail $u$.
\begin{equation}\label{eq:pruneddual}
  \sum_S y_S p(S)\le \sum_{a=uv} x_a(\ell_a-\lambda_u+\lambda_v)_+,
  \qquad
  \ell_a=\sum_{S:\,a\text{ crosses } S} y_S .
\end{equation}
Indeed, the right side is the maximum weighted sum of the constraint
left sides over the box $0\le z\le x$. The coefficient of $z_a$ in that
sum is $\ell_a-\lambda_u+\lambda_v$.

We use the standard uncrossing operation for skew-supermodular
cut requirements (see, e.g., Hirai~\cite{Hirai16}), keeping the
vertex multipliers fixed. Suppose the inequality fails. Fix $\lambda$ and $\sum_S y_S$ from a
violating choice, omitting the empty set. Maximize the violation on this
compact simplex. Among maximizers minimize $\sum_S |S|y_S$, then maximize
$\sum_S |S|^2y_S$. We claim that the sets with $y_S>0$ are laminar. Suppose
$A,B$ overlap and neither contains the other. Remove
$\min\{y_A,y_B\}>0$ from each and transfer this amount to each of two new
sets. If $p(A\cap B)=\min\{p(A),p(B)\}$, use $A\cap B,A\cup B$.
Otherwise use $A\setminus B,B\setminus A$, since each maximum is attained
in its corresponding difference. Both operations preserve the left side.
Neither can increase any $\ell_a$, by submodularity of the undirected
cut indicator of a single edge, applied to $A,B$ or to $A,V\setminus B$.
The differences strictly decrease the first tie criterion. The intersection
and union preserve that criterion and strictly increase the second.
This proves laminarity.

View the support as an inclusion tree, adjoining $V$ at the top. Give
the edge above $S$ length $y_S$ and map each vertex to its smallest
containing node. The tree distance between the images of $u,v$ is $\ell_a$.
For the directed constraint we will count only the part of this route
ascending from $u$ to the lowest common ancestor. To account for the
multipliers, move the image of each vertex $v$ toward the top by
$\lambda_v$, stopping there if necessary.

For arc $uv$ consider the motion of the head first. Its ascent can raise
the lowest common ancestor by at most $\lambda_v$, so the length counted
from the tail is now at most $\ell_a+\lambda_v$. Ascending from the tail
subtracts $\lambda_u$ from that length down to zero. Once the tail has
reached the common ancestor it stays an ancestor of the head. The final
ascending length is therefore at most $(\ell_a-\lambda_u+\lambda_v)_+$.

Finally cut the tree at an interior point of the edge above $S$ and take
the vertices whose new images lie below it. This shore excludes $r$ and
contains exactly the same vertices of positive requirement as $S$, since
all these images stayed fixed. Its original exit capacity is at least
$p(S)$, even if the shore is empty. Integrate along the tree, ignoring the
finitely many image points. Each arc is an exit along precisely the
ascending portion of its new route. Thus the integral is at least the
left side of \eqref{eq:pruneddual} and at most its right side, a contradiction.
\end{proof}

Apply the lemma to each row. Then restore $z_a$ to $x_a$ for every arc
crossing no eligible arm in that row. We use $z=z^r$ for the resulting
capacities. Restoration keeps all the undirected cut lower bounds. We
will use the vertex inequalities only before restoration.

\begin{corollary}\label{cor:armprice}
For every eligible arm let $K'$ be the shore of its cut avoiding $r$.
For every $D'\subseteq K'$ containing all protected terminals of $K'$,
\begin{equation}\label{eq:price}
      z(\delta K')\le 2x^-(K')+x^+(D').
\end{equation}
\end{corollary}
\begin{proof}
Work before restoration, which leaves this cut unchanged.
The set $M=K'\setminus D'$ contains no positive requirement or root.
Summing the vertex inequalities gives $z^+(M)\le z^-(M)$. Writing
$x(A,B)$ for capacity from $A$ to $B$, we have
\[
\begin{aligned}
 z^+(K') &\le z^+(M)+x(D',V\setminus K')\\
         &\le x^-(K')+x(D',M)+x(D',V\setminus K')
          =x^-(K')+x^+(D').
\end{aligned}
\]
Add $z^-(K')\le x^-(K')$.
\end{proof}

\subsection{Every residual cut retains capacity}

We discarded capacity independently in the rows. To show that the
remaining capacities add up to enough, we choose a single instant and a
single part for each residual cut, before looking at any row.

\begin{lemma}\label{lem:residualcut}
If $A\subseteq V$ separates a demand but cuts no edge of any purchased path,
then
\[
              \sum_r z^r(\delta A)\ge (1-\sigma)/2 .
\]
Consequently the completion on the contracted graph costs at most
$C\sum_r c z^r$, where $c z^r$ charges each arc the cost of its edge.
\end{lemma}
\begin{proof}
Fix a demand $Q$ separated by $A$. Take the first inspected instant at
which its endpoints are together in an inactive part or a good pair meets
$Q$. The final partition guarantees such an instant. When a good pair
meets $Q$, let $i$ be its representative. Select a part $T$ and two
vertices in it on opposite sides of $A$ as follows.
\begin{itemize}
\item At inactivity take the inactive part and the two endpoints of $Q$.
\item If $Q$ is internal to one arm of the good pair, take that arm and the
two endpoints of $Q$.
\item If $Q$ spans the good pair, the two endpoints of the representative
$i$ lie on the same side of $A$ by the purchase. Take the arm in which the
endpoints of $Q$ and $i$ are on different sides, and use these two vertices.
\end{itemize}
These exhaust the possibilities since a demand meeting an isolated pair lies
in its union. In the internal case let $U$ be the largest earlier good arm
of this same signature on the side of $T$, or $\varnothing$ if there is
none. These arms form a chain by coarsening, identified by the endpoint of
$i$ in $T$. Take $U=\varnothing$ in the other two cases.

Both designated vertices lay in active exterior parts at every earlier
good occurrence. For endpoints of $Q$ this follows from the stopping rule,
since an inactive part containing either endpoint must contain both. In the
spanning case $i$ was separated throughout the earlier history. A good
pair meeting $i$ then would have shared its signature by
Lemma~\ref{lem:signatures}, so it would already have met $Q$. In particular,
both vertices belong to $T\setminus U$.

Now fix a row and write $h'=p_Q^r$. At a good pair write
$p'=p_i^r$, $e_T=q_T^r-p'$ and, for $U\ne\varnothing$, $e_U=q_U^r-p'$.
Put $e_{\varnothing}=0$. We prove the respective lower bounds
\begin{equation}\label{eq:threecuts}
 z^r(\delta A)\ \ge\
 \begin{cases}
 h'-q_T^r/2 &\text{at inactivity},\\
 h'-(p'+e_T+e_U)/2 &\text{if $Q$ is internal},\\
 h'-e_T &\text{if $Q$ spans the pair}.
 \end{cases}
\end{equation}

\paragraph{When both vertices are protected.}
This happens if $r\in T$. Indeed, an arm at the chosen instant or later
that meets $T$ must contain all of $T$ and hence the root. An eligible
root arm cannot miss $T$ in this case. Earlier protection follows from
exterior activity.

The same conclusion holds if some earlier eligible arm $W\subseteq T$ has
a different signature from the chosen pair, counting every signature as
different at inactivity. To see this, the representative of $W$ must have
met by the chosen instant. Otherwise it crosses $T$, contradicting
inactivity or Lemma~\ref{lem:signatures}. Every eligible arm at the chosen
instant or later therefore has a different signature from $W$. By
Lemma~\ref{lem:eligible} it contains $W$ if it contains $r$, and misses
$W$ otherwise. The same holds for $T$ by coarsening, since $W$ is a
nonempty subset of $T$. This proves protection in both situations.

The designated vertex opposite $r$ across $A$ gives a retained cut bound
of $h'$ in the first two cases of \eqref{eq:threecuts}, and at least
$\min\{h',p'\}$ in the last. This suffices since $h'\le q_T^r=p'+e_T$
when $Q$ spans the pair.

\paragraph{When the interior is unchanged.}
In the remaining situation $r\notin T$. Every earlier eligible arm meeting
$T$ is contained in $T$ and must belong to the chosen signature. This rules
out all such arms at inactivity. In the spanning case an earlier occurrence
of this signature would already have met $Q$. In the internal case these arms
are contained in $U$, since the other endpoint of $i$ is still outside
$T$. No contemporary or later arm splits $T$. Thus every arc with both
ends in $C'=T\setminus U$ has its full original capacity after restoration.

\begin{figure}[tbp]
\centering
\begin{tikzpicture}[x=1cm,y=1cm]
 \draw[part] (-5.35,0) rectangle (5.35,3.55);
 \draw[draw=blueink,fill=white,rounded corners=4pt]
       (-1.6,2.1) rectangle (1.6,3.12);
 \node[text=blueink] at (-1.25,2.62) {$U$};
 \node[text=pine] at (-5,3.2) {$T$};
 \draw[grayink,dashed] (0,-.24)--(0,3.9);
 \node[text=grayink,anchor=east] at (-.08,3.84) {$A$};
 \node[text=grayink,anchor=west] at (.08,3.84) {$V\setminus A$};
 \node[text=blueink] at (-3.4,.42) {$C'\cap A$};
 \node[text=blueink] at (3.4,.42) {$C'\setminus A$};
 \node[dot] (qa) at (-3.4,1.42) {};
 \node[dot] (qb) at (3.4,1.42) {};
 \draw[road,->] (-1.9,1.54)--(1.9,1.54);
 \draw[road,->] (1.9,1.17)--(-1.9,1.17);
 \draw[extra,->] (-2.68,1.95)--(-.58,2.55);
 \node[text=rust,anchor=south] at (-2.48,2.44) {$x^-(U)$};
 \draw[extra,->] (4.32,1.84)--(5.96,2.5);
 \node[text=rust,anchor=south] at (4.58,2.47) {$x^+(T)$};
\end{tikzpicture}
\caption{The internal case. The dots are the endpoints of $Q$. The two
directed cut constraints inside $C'$ count each arc between the two sides
once, in its own direction. An exit from either side that leaves $C'$
must enter $U$ or leave $T$. The residual cut may split $U$.}
\label{fig:inside}
\end{figure}
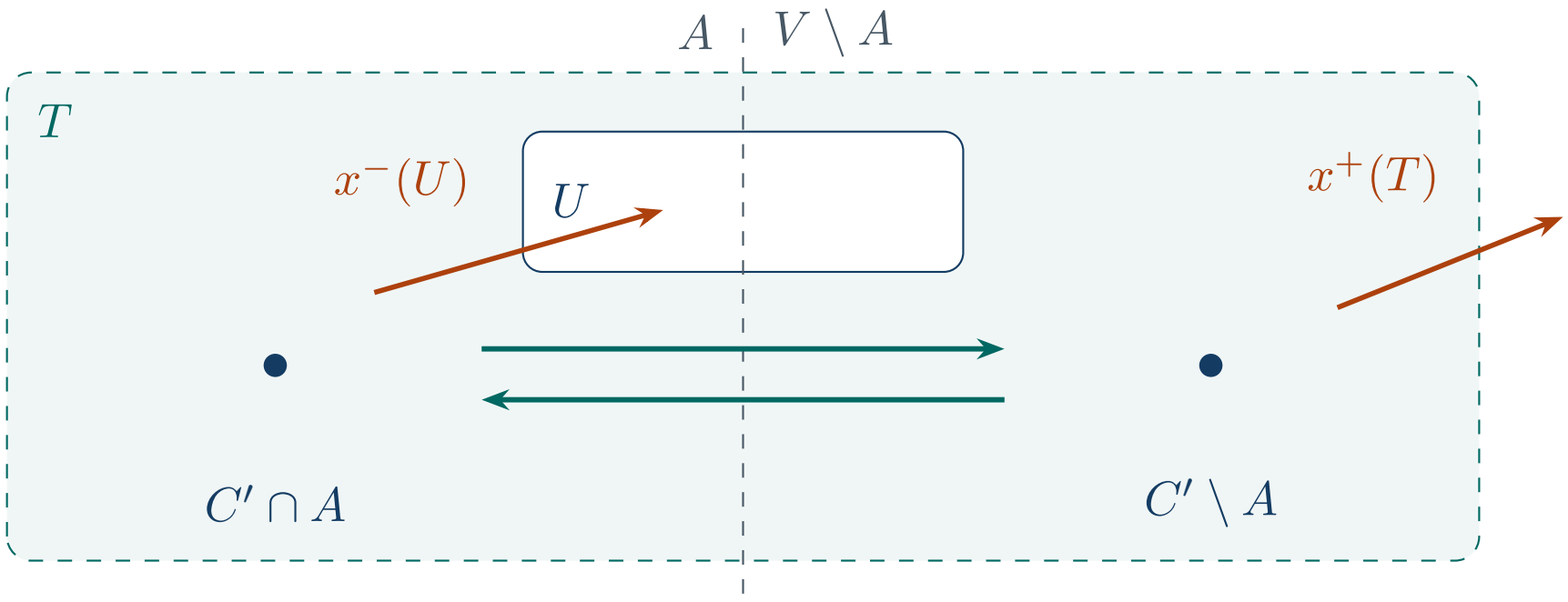

Apply the original directed requirements to $C'\cap A$ and $C'\setminus A$.
As Figure~\ref{fig:inside} illustrates, summing their exit capacities counts
each crossing arc internal to $C'$ once and adds $x^+(C')$. This last term
is at most $x^+(T)+x^-(U)$. When $U$ is nonempty it excludes $r$ and
contains a representative endpoint, so $x^+(U)\ge p'$ and $x^-(U)\le e_U$.
The two requirements sum to $2h'$ in the first two cases and to $h'+p'$
in the spanning case. Using $x^+(T)\le q_T^r$ now gives
\[
  z^r(\delta A)\ \ge\
  \begin{cases}
    2h'-q_T^r &\text{at inactivity},\\
    2h'-p'-e_T-e_U &\text{if $Q$ is internal},\\
    h'+p'-q_T^r &\text{if $Q$ spans the pair}.
  \end{cases}
\]
Averaging the first two bounds with zero gives \eqref{eq:threecuts}.

\paragraph{Summing the rows.}
An inactive $T$ has $q_T\le1+\sigma$. At good occurrences
$\sum_r e_T\le\delta$ and $\sum_r e_U\le\delta$, since $T,U$ were chosen
independently of the row and a nonempty $U$ has the same representative.
Summing \eqref{eq:threecuts} gives lower bounds $(1-\sigma)/2$,
$1/2-\delta$, and $1-\delta$, respectively. The first is the smallest.

Every cut separating a remaining demand in the contracted graph lifts to
such a cut $A$. Thus after contracting and discarding loops we can scale
the sum of retained capacities by $2/(1-\sigma)$ to obtain a feasible
undirected cut vector. Every part grown by ordinary growth separates a
demand, so it has load at least one under this vector. The total new price
is therefore at most the cost of the vector, by the edge price constraints.
The active degree argument of Lemma~\ref{lem:timed} bounds the cost of
the pruned forest by twice this price. The product of the two factors is $C$.
\end{proof}

\subsection{The cost of retained capacity}

The part of each edge cost left after subtracting its separating prices
is nonnegative. Weighted by $X$ these remainders sum to $J$, so $J$
also bounds their cost under the retained capacities. To price the rest,
fix an instant and a row. Write $L_U=z^r(\delta U)\le q_U^r$ for the
retained load of a part. If $p_*=p_*^r(t)>0$, mark the endpoint parts
$U_1,U_2$ of a currently separated demand attaining $p_*$. The demand
need not be primary. Both marked parts have load $q^r_{U_j}\ge p_*$.
By \eqref{eq:Z},
\begin{equation}\label{eq:marked}
   \sum_{U\ \mathrm{separating}}L_U
       \le E_r(t)+\min\{2p_*,L_{U_1}+L_{U_2}\}.
\end{equation}
Indeed, $E_r(t)$ covers all unmarked loads, and adding $2p_*$ covers
the full original sum. If $p_*=0$, mark nothing and use just $E_r(t)$.

For primary $k(U)$ put $s_U^r=q_U^r-p_{k(U)}^r$ and
$S_r=\sum_{U\ \mathrm{separating}}s_U^r$. Their sums over rows are
$s_U$ and the total separating slack at this instant, respectively.
The following observation explains where $P$ enters the calculation.
If three separating parts have $q_U^r\ge h'$ then
\[
                        h'\le P_r(t)+S_r .
\]
Indeed, all three primaries have service at least $h'-S_r$, and at least
two are distinct. The later of these two in the fixed order has a live
label and an earlier demand of service at least $h'-S_r$.

\begin{lemma}\label{lem:retainedcost}
The restored vectors satisfy
\begin{equation}\label{eq:retainedcost}
 \sum_r c z^r\le J+Z+\tfrac52 P+(10+2/\delta)D_s
                  +G+F+K+D_n+b_p Y_{\mathrm{free}} .
\end{equation}
\end{lemma}
\begin{proof}
We bound the minimum in \eqref{eq:marked}. In every row we allow a
basic amount $\tfrac52 P_r(t)+5S_r$ once. We specify the additional
charges, first for pairs that are not good and then for good pairs.

\paragraph{A larger component.}
If the component containing the marks has more than two vertices, one
mark $U$ has at least two distinct neighbors. Fix demands to two such
neighbors at every part with this property before considering the rows.
One of the two, say $Q$, goes to an unmarked part. Thus three loads are
at least $p_Q^r$, since $p_Q^r\le p_*$. Using $p_*\le q_U^r$ gives
\[
    2p_*\le 2P_r(t)+2S_r+2(q_U^r-p_Q^r).
\]
For each fixed choice of $Q$ the nonnegative differences $q_U^r-p_Q^r$
sum over rows to $s_U$. Even if the choice depends on the marks, the
last term therefore costs at most $4s_U$ across rows, and at most
$4D_s$ in total.

\paragraph{An isolated pair failing a test.}
For an isolated marked pair let $i$ be its representative and $p'=p_i^r$.
Throughout we can use
\[
       2p_*\le q_{U_1}^r+q_{U_2}^r\le 2p'+S_r .
\]
Apply only the first failed test.
\begin{enumerate}
\item Let $m\ge n'$ be the two arm slacks summed over rows. If $m>\delta$,
bound $p_*$ by the load of the arm of smaller slack. Summing $2p_*$
over rows marking this pair costs at most
$2(1+n')\le 2(m+n')/\delta$, since $\delta\le1$. Isolated pairs are
disjoint at the given instant, so this costs at most $2D_s/\delta$ in total.

\item If $\theta_i<b_p$, then $p'-c_i^r=\min\{p',\max_{j<i}p_j^r\}\le P_r(t)$
because $i$ is primary. Thus $2p_*\le 2P_r(t)+S_r+2c_i^r$.
Across marking rows, the last term is at most $2\theta_i$. Charge
$\theta_i$ to each arm.

\item On failure of the variation test, fix one exterior witness $Q_i$
for this pair at this instant, the same in all rows. Its service is at most
$p_*$ and occurs at a third part. Hence $p_{Q_i}^r\le P_r(t)+S_r$ and
\[
      2p_*\le 2P_r(t)+3S_r+2(p'-p_{Q_i}^r)_+ .
\]
The last term costs at most $2\operatorname{TV}(i,Q_i)\le2\delta$ over
marking rows. Charge $\delta$ to each of the two parts containing the
endpoints of $Q_i$.
\end{enumerate}
We settle the charges from the second and third tests together below.

\paragraph{A good pair.}
If $5\beta'/4>p'$, a third separating part has load at least $4p'/5$.
So do the two marks, giving $2p_*\le\tfrac52P_r(t)+\tfrac72 S_r$.
If instead $p'\le P_r(t)$, use $2p_*\le2P_r(t)+S_r$.

We may now assume $p'>P_r(t)\ge0$ and $5\beta'/4\le p'$. Switch to the
retained loads in \eqref{eq:marked}. For each arm $U$, $e_U=s_U^r$.
If it is ineligible then $e_U\ge p'/4$, giving $L_U\le p'+e_U\le5e_U$.
If it is eligible and avoids $r$, it has no protected terminals. Apply
\eqref{eq:price} with $K'=U$ and $D'=\varnothing$ to get
$L_U\le 2x^-(U)\le2e_U$, since $x^+(U)\ge p'$.

For an eligible arm $U$ containing $r$, put $K'=V\setminus U$.
The protected terminals there lie in active parts exterior to the pair.
Every exterior separating part is light. Indeed, its primary differs
from $i$, and two different primary demands with service above $P_r(t)$
would contradict the definition of $P_r(t)$. Take the shore $R$ avoiding $r$ from
Lemma~\ref{lem:light} for all these light parts, including also all
exterior active nonseparating parts in $R$. Take $D'=R\cap K'$ in
\eqref{eq:price}. Since $R\cup K'$ avoids $r$ and contains the opposite
representative endpoint, submodularity gives
\[
       x^+(D')\le x^+(R)+x^+(K')-p' .
\]
Now $x^+(K')\ge p'$ and $x^+(K')+x^-(K')=p'+e_U$, so
\[
       L_U\le 2x^-(K')+x^+(D')\le 2e_U+x^+(R).
\]
The two arms together therefore use at most $5S_r$ apart from the
single term $x^+(R)$. At most one root arm is charged per row and
instant. In the bound of Lemma~\ref{lem:light}, the long injections
integrate to at most $G$, the forward slacks of the light parts to at most
$F$, and the exits of active nonseparating parts to at most $K+D_n$
by $x^+(U)\le q_U^r$.

\paragraph{Repeated exterior witnesses.}
The variation charges can reach the same part many times, even through
the very same witness demand. Fix a separating part $U$ with primary $k$.
Let $i_1,\ldots,i_m$ be the representatives charging a witness endpoint
here at the current instant. They are distinct since each belongs to one
isolated pair, and all differ from $k$ since their pairs are exterior to
$U$. Each has $\theta_i\ge b_p$ by the order of the tests.
Put $y'=\min\{\theta_k,b_p\}$. We claim that
\begin{equation}\label{eq:witnesses}
                         m\delta+y'\le s_U+b_p .
\end{equation}

Take the owner intervals of these $m$ demands and $k$. For the earliest
demand $j$ among them in the fixed global order, replace its interval by
$(0,p_j^r]$ in every row, even when its original interval was empty.
Every later nonempty interval begins at or above $p_j^r$. Thus the intervals
remain disjoint and $j$ contributes one unit in total. Before any further
change their lengths summed over rows are at least
$1+(m-1)b_p+y'$. If $j=k$ the bound follows from $y'\le b_p$, also for
$m=0$.

For each exterior representative $i$, truncate its interval from above
at $p_{Q_i}^r$. This loses at most $(p_i^r-p_{Q_i}^r)_+$ in row $r$,
hence at most $\delta$ across rows. Every remaining interval now fits
under $q_U^r$, since $k$ and all the $Q_i$ cross $U$. Disjointness gives
\[
             1+(m-1)b_p+y'-m\delta\le 1+s_U .
\]
This is \eqref{eq:witnesses} because $b_p=2\delta$.

If $k$ was bought, $y'=b_p$ and there is no threshold charge at $U$.
Then $m\delta\le s_U$. Otherwise a threshold charge at $U$ occurs at
most once and is at most $y'$. Thus the two types of charge together cost
at most $D_s+b_pY_{\mathrm{free}}$ after integration.

Finally, the integral of $E_r(t)$ summed over rows is $Z$. The basic
allowance costs $\tfrac52P+5D_s$. The two fixed neighbors, the large
slack case and \eqref{eq:witnesses} add $(4+2/\delta+1)D_s$ in slack.
Adding the unspent primary term, the root shore terms and $J$ gives
\eqref{eq:retainedcost}.
\end{proof}

\begin{proposition}[Completion by isolated pairs]\label{prop:pair}
The candidate obtained by contracting the purchased paths and completing
by ordinary growth satisfies
\begin{equation}\label{eq:final}
 \pair\le B-J-D_s+
 C\bigl[2D+3F+2\ex+Z+\tfrac52P+G+(4C+10)D_s+2J\bigr].
\end{equation}
\end{proposition}
\begin{proof}
Add \eqref{eq:buyreps} to $C$ times \eqref{eq:retainedcost}, by
Lemma~\ref{lem:residualcut}. The two terms in $Y_{\mathrm{free}}$
cancel since $Cb_p=1$. Substitute $Y_s=B-J-D_s$, $2/\delta=4C$ and
$K+D_n\le J$.
\end{proof}
\section{The algorithm and its running time}\label{sec:algorithm}

We collect the steps for a rational feasible point. Keep the growth
history fixed after the initial reduction. Choose fixed orders for
ties. Compute the primary labels, owner intervals and paired owner
paths of Section~\ref{sec:setup}. Run the following trials.

\begin{enumerate}
\item Use timed completion without purchases, with the centers of
Proposition~\ref{prop:D}, and with the greedy triples of
Lemma~\ref{lem:triples}, as three separate trials.
\item Run the deletion tests of Lemma~\ref{lem:packing}. These are the
two families of distance tests in Lemma~\ref{lem:dist}, the networks
used by the shortcut rule in Lemma~\ref{lem:shortcut} in the two runs,
and the two overlap tests of Lemma~\ref{lem:fail}. After any deletion,
keep its purchase and restart with the remaining labels. A pass without
a deletion supplies the restored walks and matches. Use one timed
completion for all the accumulated deletion purchases.
\item Use two further timed completions, one with the paired centers of
Proposition~\ref{prop:G}, the other with the groups of
Proposition~\ref{prop:ray}. Take the cheapest forest from all timed
completions.
\item Independently, buy the representative paths of
Section~\ref{sec:finish} and complete by ordinary growth on the quotient.
Return the cheaper of this forest and the best timed completion,
lifting through the initial contractions.
\end{enumerate}

In particular we do not optimize over arbitrary sets of terminals.
The level shifts in the width proof, the simultaneous flow defining
$G$ and its contacts, and the pruned capacities in the completion
proof only certify inequalities. For example, to run the second
center trial we need the durations of the labels and their distances
to the centers. We do not need to find the portion of a simultaneous
flow that witnesses each attachment gain.

\paragraph{Finite lists.}
Growth and timed completion have polynomially many events.
Max-flow and shortest-path computations suffice to obtain the lists
of paths, taking simple decompositions of polynomial size by discarding
cycles and exhausting at least one arc at a time. Pairing masses by
intervals takes at most the sum of the two list sizes. The center lists,
triples and distance thresholds are polynomial in number. Each restart
removes at least one label, so it remains to bound one pass of the
restoration and matching procedure.

On a physical edge, distance from a vertex is the minimum of the two
affine distances via its ends. The image of the edge in the price tree
runs over at most the number of segments in the tree. Projection onto
any fixed route thus has polynomially many affine pieces. The two
regions for a given label are defined from these data before any
shortcuts are made. Consequently the subdivisions in
Section~\ref{sec:restore}, including isolated contacts and the ends
of intervals of equality, have polynomial size. The discounted integral
is affine on each piece of a raw path. We find each stopping point
by scanning in order. Take the first point on a plateau for a first
attainment. If the full integral equals its cap we keep the whole
stopped walk, continuing to the physical root when the route has
length at most $al_i$. Each
application of the shortcut rule uses at most one jump per earlier
label, each jump consisting of two shortest paths.

Subdivide the price tree as in Lemma~\ref{lem:fail}. List overlaps
at a physical port on each open segment, before imposing a common
offset. Two overlapping labels can have different offsets there.
These lists are polynomial since on a segment each traversal and mass
interval is fixed. For the common offset take the union of the
breakpoints pulled back from the tree. Each one-sided choice is
represented by an open interval and one of its ends. The limiting
contacts require only affine evaluation, keeping the traversals and
matching of the open interval. Lemma~\ref{lem:groups} bounds the
subsequent subdivision of masses. All purchases can be pruned to
networks on the original vertices after the required paths have been
joined. Lemma~\ref{lem:centers} and Proposition~\ref{prop:ray} make the
selections by conditional expectations of polynomially many terms.

\paragraph{Binary arithmetic.}
In growth, divide residual costs by one or two to reach the next
event. A common cost denominator therefore grows by at most a factor
two per event. Rational flows can use a common denominator of their
capacities, and their path decompositions require only subtraction.
Discount powers have polynomial bit length since their bases are fixed
rationals and their exponents are bounded by the number of labels.
Region boundaries, stopping points, traversal breaks and limiting
contacts are found in this order by a bounded number of stages of
rational affine calculations. Between stages we can take the product
of the polynomially many denominators as a common denominator. Even
along a long chain of matches, composing translations of mass intervals
requires only additions and subtractions. Finally, probability products
have at most polynomially many factors. These operations and the
comparisons of scores take polynomial time in the binary input length.

\clearpage
\appendix
\section{Notation for the rounding proof}\label{sec:notation}

The table lists quantities used across sections. The parameters for
the numerical bound are in Table~\ref{tab:parameters}. Row indices
are often suppressed when the row is fixed.

\begingroup\small
\renewcommand{\arraystretch}{1.03}
\begin{center}
\begin{tabular}{@{}p{2.35cm}p{11.38cm}r@{}}
\toprule
Symbol & Meaning & Section\\
\midrule
$P_i,H_i$ & Demand $i$ and the time when its endpoints meet.
Demands are ordered by nonincreasing meeting time, with fixed ties. & \ref{sec:setup}\\
$p_i^r,x^r$ & Share of $i$ and directed capacities in the row of root $r$. & \ref{sec:setup}\\
$X_e^r,q_U^r$ & Undirected capacity of $e$ and load across the cut of $U$. Omitting $r$ means summing over rows here. & \ref{sec:setup}\\
$Y_s,K,Y$ & Separating, additional and total growth, $Y=Y_s+K$. & \ref{sec:setup}\\
$D_s,D_n,L_0$ & Integrated load above one in the two kinds of growth, and unused edge cost weighted by $X$. & \ref{sec:setup}\\
$B,J$ & LP cost, and the part $J=B-Y_s-D_s$ left after charging all separating cuts. & \ref{sec:setup}\\
$\loc,t_0,s$ & Best timed cost and its savings $2Y-\loc$ and $2B-\loc$. & \ref{sec:setup}\\
$\ell_v$ & Lifetime of an endpoint label as primary at its part. & \ref{sec:setup}\\
$F,W,\ex$ & Integrated forward slack, reverse capacity, and total directed excess $\ex=2W+J$. Also $D_s=F+W$. & \ref{sec:setup}\\
$c_i^r,\theta_i$ & Increase of the running maximum share in row $r$ at $i$, and its sum over roots. & \ref{sec:setup}\\
$p_*^r(t), M$ & Largest share of a separated demand, and twice its integral summed over rows. & \ref{sec:setup}\\
$E_r(t), Z$ & Separating load in a row beyond $2p_*^r(t)$, and its integrated sum $Z=B-J-M$. & \ref{sec:setup}\\
$D_i^r,D$ & Separating root time before either endpoint joins the root or the endpoints meet, and its sum weighted by $c_i^r$. & \ref{sec:setup}\\
$\Gamma,N,E$ & Remainder of path pair costs in \eqref{eq:owner}, nonprimary endpoint time and omitted root time, all with owner weights. & \ref{sec:setup}\\
\midrule
$P_r(t),P$ & Highest level reached by a live label outside the owning demand, and its integrated sum. & \ref{sec:width}\\
$L$ & Upper bound $t_0/(2-A)$ on total deleted lifetime. & \ref{sec:exterior}\\
$m_v,l_v$ & Share and truncated duration of a label in a given row. The truncations for $G$ and $T$ are different. & \ref{sec:exterior}, \ref{sec:rays}\\
$G$ & Maximum duration-weighted simultaneous flow from the sources in Section~\ref{sec:exterior}, including deleted labels. & \ref{sec:exterior}\\
$T$ & Total mass times duration of the surviving rays. & \ref{sec:rays}\\
$G_i,g_i,d_i$ & Route of ray $i$ in the price tree, coordinate of projection onto it and distance off the route. & \ref{sec:restore}\\
$v,I,X_*$ & Excess of a full walk, length of missed crossings, and total restoration charge of both types of walks. & \ref{sec:restore}\\
$R,\mathcal U(u)$ & Bound on unoccupied parent capacity and weighted duration of failures at offset $u$. & \ref{sec:matches}\\
$\pair$ & Cost of the forest obtained by buying representative paths and completing by ordinary growth. & \ref{sec:finish}\\
\bottomrule
\end{tabular}
\end{center}
\endgroup

\clearpage
\section*{Disclosure of AI use}
Generative AI tools, mostly OpenAI's ChatGPT, but also Anthropic's Claude,
were used extensively in developing the algorithms and proofs,
including the main rounding argument, and in preparing
the manuscript and figures. They also assisted with literature
searches, proof audits and small-instance checks. 
The authors take full responsibility for all content.

\small
\phantomsection
\addcontentsline{toc}{section}{References}
\newcommand{\etalchar}[1]{$^{#1}$}

\end{document}